\documentclass[11pt,letterpaper]{article}
\usepackage[T1]{fontenc}
\usepackage[utf8]{inputenc}
\usepackage{lmodern,microtype}
\usepackage[letterpaper,hmargin=1.02in,top=.94in,bottom=1.02in,headheight=14pt,headsep=15pt]{geometry}
\usepackage{amsmath,amssymb,amsthm,mathtools}
\usepackage{booktabs,enumitem,xcolor,pgfplots,fancyhdr}
\pgfplotsset{compat=1.18}
\usepackage{xurl}
\usepackage[unicode,breaklinks=true]{hyperref}
\definecolor{ink}{HTML}{163A53}
\definecolor{sea}{HTML}{006D70}
\definecolor{rust}{HTML}{AC4825}
\hypersetup{colorlinks=true,linkcolor=ink,citecolor=sea,urlcolor=sea,
 pdftitle={Entropy and covariance at a fixed action law in classical mechanics},
 pdfauthor={Haobo Ma, Wenlin Zhang, Ivo D. Dinov}}
\setlist[enumerate]{leftmargin=1.9em,itemsep=3pt,topsep=4pt}
\allowdisplaybreaks[2]
\numberwithin{equation}{section}
\newtheorem{theorem}{Theorem}[section]
\newtheorem{lemma}[theorem]{Lemma}
\newtheorem{proposition}[theorem]{Proposition}
\newtheorem{corollary}[theorem]{Corollary}
\theoremstyle{definition}
\newtheorem{example}[theorem]{Example}
\theoremstyle{remark}

\newcommand{\R}{\mathbb{R}}
\newcommand{\C}{\mathbb{C}}
\newcommand{\Z}{\mathbb{Z}}
\newcommand{\E}{\mathbb{E}}
\newcommand{\T}{\mathbb{T}}
\newcommand{\Sone}{\mathbb{S}^1}
\newcommand{\Stwo}{\mathbb{S}^2}
\newcommand{\dd}{\mathrm{d}}
\newcommand{\ii}{\mathrm{i}}
\newcommand{\ee}{\mathrm{e}}
\newcommand{\Var}{\operatorname{Var}}
\newcommand{\Cov}{\operatorname{Cov}}
\newcommand{\tr}{\operatorname{tr}}
\newcommand{\diag}{\operatorname{diag}}

\newcommand{\GL}{\operatorname{GL}}
\newcommand{\KL}{\operatorname{KL}}
\newcommand{\TV}{\operatorname{TV}}
\newcommand{\re}{\operatorname{Re}}
\newcommand{\im}{\operatorname{Im}}

\newcommand{\Fish}{\mathcal{I}}

\newcommand{\Smax}{S_{\max}}

\newcommand{\uG}{u_{\mathrm{G}}}
\newcommand{\ustar}{u_{*}}
\newcommand{\ustarstar}{u_{**}}
\newcommand{\abar}{\bar a}
\newcommand{\Om}{\Omega}

\newcommand{\doi}[1]{\href{https://doi.org/#1}{\nolinkurl{#1}}}
\newcommand{\law}{\mathcal L}

\begin{document}
\begin{center}
{\LARGE\bfseries Entropy and covariance at a fixed action law\\[4pt] in classical mechanics\par}
\vspace{10pt}
{\large Haobo Ma$^{1}$,\quad Wenlin Zhang$^{2,1}$,\quad Ivo D. Dinov$^{3}$\par}
\vspace{6pt}
{\small $^1$ChronoAI Pte Ltd, Singapore\\
$^2$National University of Singapore, Singapore\\
$^3$University of Michigan,
Ann Arbor, Michigan 48109, USA\\[2pt]
Correspondence to \href{mailto:statistics@umich.edu}{statistics@umich.edu}\par}
\end{center}
\thispagestyle{plain}

\begin{abstract}
\noindent
This study is motivated by the information-theoretic formulation of classical mechanics proposed by Carcassi
and Aidala, and a subsequent inquiry about uncertainty, invariant entropy, and directional degrees of freedom based on complex-time (kime) representation. Specifically, we study the covariance area of a canonical pair when the action distribution is prescribed and the entropy is bounded below. We show that uniform conditional phases maximize both entropy and covariance area, while a two-mode example disproves the proposed area minimum. For centered ensembles with any joint action density of finite entropy and finite first moments, we determine the entire set of attainable covariance areas. Each point on its lower boundary is realized by conditionally independent second-harmonic Gibbs laws. The actions may remain dependent,
and minimizing one area uses the entire entropy allowance.

For an exponential action of unit mean, every centered minimizer becomes a saddle point when the mean is free and the entropy deficit $C$ is positive. The unrestricted minimum lies strictly above the Gaussian bound $\ee^{-C}$. We derive the relative excess $C^8/162+O(C^9)$ as $C\downarrow0$ by projecting onto the radial distribution of a Gaussian. As $C\to\infty$, a projection onto the major covariance axis gives a limiting ratio determined by an optimal sign distribution for a Rayleigh random variable. Its value is approximately $1.02717$, compared with $1.13921$ under centering.

We distinguish the fixed-action problem from optimization at a fixed symplectic spectrum. We also show that covariance spectra determine the symplectic form only up to sign and give the finite-entropy equality criterion for mixtures of Wigner rotations on a massive classical spin orbit.
\end{abstract}
\noindent{\small\textbf{Keywords}\quad Action-angle variables, kime representation, relative entropy, symplectic spectrum, generalized von Mises distribution, classical spin.}

\newpage

\section{Introduction}\label{sec:intro}
An ensemble of harmonic oscillators can be prepared with prescribed energies while the phases vary from one trial to another. While the energy histogram fixes the mean squared distance from the origin in scaled phase space, it says little about the shape of the covariance ellipse. A phase that is uniform at each energy gives a circular covariance ellipse. Concentrating the phase around two opposite directions narrows the ellipse while leaving every energy unchanged. The question is how much narrowing a prescribed loss of entropy permits.

For a canonical pair $(q,p)$ with covariance matrix $\Sigma$, write $u=\sqrt{\det\Sigma}$. The ellipse of unit Mahalanobis radius has area $\pi u$. At entropy $S$ the classical Gaussian inequality gives
\begin{equation}\label{eq:flatUP}
  \sigma_q\sigma_p\ge u\ge \frac{\ee^S}{2\pi\ee}.
\end{equation}
The first inequality is an equality when the covariance off the diagonal vanishes, whereas the second is an equality precisely for a Gaussian. Hamiltonian evolution preserves the entropy relative to Liouville measure. Whether it preserves the covariance area depends on the dynamics. These distinctions enter the information-theoretic formulation of classical mechanics developed by Carcassi and Aidala \cite{CarcassiAidalaBook,CarcassiAidalaEntropy}.

Dinov \cite{Dinov2026} formulated questions about uncertainty, invariant entropy, and directional degrees of freedom in the complex-time or \emph{kime} representation. We use the action--angle identification, the circular entropy and Fisher inequalities, the injective Poisson-bracket formula, the aggregate determinant bound, and the one-mode diffusion model of that work. Its Conjecture~3.22(ii) asks whether uniform phases simultaneously minimize all within-mode areas at a fixed joint action law and an entropy floor. As Proposition~\ref{prop:counterexample} disproves this assertion with two modes, the main problem here is to determine what can be attained in its place.

The answer depends critically on centering. Section~\ref{sec:center} gives an additive entropy cost for every centered area vector, including equality and stability. Section~\ref{sec:free} reduces the unrestricted problem for a single mode to four parameters. The angular family is the generalized von Mises family of order two \cite{Gatto}. The constraints determine how its parameters depend on the action. Sections~\ref{sec:small} and~\ref{sec:large} obtain matching bounds at the two ends of the entropy range by projecting relative entropy onto different observables.

The remaining sections connect this optimization to mechanics. Phase diffusion and Hamiltonian mixing can both take the covariance to its maximal value, by different mechanisms. At a fixed symplectic spectrum the admissible areas instead obey the Gaussian marginal theorem of Eisert, Tyc, Rudolph, and Sanders \cite{EisertTycRudolphSanders2008}. We examine which features survive changes of observables and reference measure, then apply the same entropy arguments to canonical spin. The sphere provides a compact example in which forgetting momentum can change the directional entropy even when the total entropy is invariant.

\section{Action, phase, and covariance}\label{sec:foundations}

\emph{Canonical coordinates and the reference measure}. 
Coordinates are ordered $z=(q_1,p_1,\ldots,q_n,p_n)$. We use
$\omega=\sum_j\dd q_j\wedge\dd p_j$ and
$\{f,g\}=\sum_j(f_{q_j}g_{p_j}-f_{p_j}g_{q_j})$.
Actions are expressed in fixed reference units and the Cartesian variables in the corresponding square-root units. This convention fixes the additive constant in differential entropy. For an oscillator of mass $m_0$ and frequency $\omega_0$, the scaling
$q=\sqrt{m_0\omega_0}\,Q$, $p=P/\sqrt{m_0\omega_0}$ yields $H=\omega_0(q^2+p^2)/2$.

On the punctured plane let $\Sone=\R/(2\pi\Z)$ and set
\begin{equation}\label{eq:chart}
 \kappa=p+\ii q=t\ee^{\ii\theta},\qquad
 J=t^2/2,\qquad (q,p)=\sqrt{2J}(\sin\theta,\cos\theta).
\end{equation}
Differentiation gives $\dd q\wedge\dd p=\dd\theta\wedge\dd J$, so $\{\theta,J\}=1$ and $\dd q\,\dd p=t\,\dd t\,\dd\theta$. The standard complex area form $(\ii/2)\dd\kappa\wedge\dd\bar\kappa=\dd J\wedge\dd\theta$ has the opposite orientation and the same unsigned measure. Exchanging the Cartesian entries sends $\kappa$ to $\ii\bar\kappa$ and reverses the bracket. For general integrable systems, these formulas apply in a regular action--angle chart \cite{Arnold}. The Cartesian variables constructed from an action need not be the original laboratory coordinates. We reserve $\tau$ for evolution time. Interpreting a latent phase in repeated measurements as this mechanical angle is an additional modeling assumption \cite{DinovVelevBook,Dinov2026}. No additional time dimension is required by the chart.

Write $\T^n=(\Sone)^n$. A state is a probability density with respect to Liouville measure. In the chart it has the disintegration
\[
  F(\theta,J)=r(J)\Phi(\theta\mid J),\qquad
  \theta\in\T^n,\quad J\in(0,\infty)^n .
\]
All conditional identities hold for $r$-almost every $J$. The uniform density is $U_n=(2\pi)^{-n}$ relative to $\dd\theta$. We call $rU_n$ the state of \emph{phase equipartition}. This term concerns a conditional distribution and implies no equality of mean energies across modes.

With natural logarithms and $0\log0=0$, set $S[f]=-\int f\log f$ and $\KL(f\|g)=\int f\log(f/g)$ in the specified measure. Write $\TV(f,g)=\frac12\int|f-g|$. Unless otherwise stated, $r\log r\in L^1$ and $0<\abar_j=\E J_j<\infty$. Splitting $\log F$ gives
\begin{equation}\label{eq:chain}
 \Smax(r)=S[r]+n\log(2\pi),\qquad
 S[F]=\Smax(r)-K[\Phi],\qquad
 K[\Phi]=\E_r\KL(\Phi(\cdot\mid J)\|U_n).
\end{equation}
The negative part of $\Phi\log\Phi$ has uniformly bounded integral on the torus. Thus, the identity includes $K=\infty$. The unique maximizer of entropy is $rU_n$, as asserted in \cite[Conjecture~3.22(i)]{Dinov2026}. For a finite floor $s\le \Smax(r)$, write $D=\Smax(r)-s$. Feasibility is exactly $K\le D$.

We will also use the Gaussian identity for a density $F$ on $\R^d$ with finite second moments and its Gaussian $G_F$ of matching mean and covariance $\Sigma$. Integrating the quadratic log density gives
\begin{equation}\label{eq:gauss}
 \KL(F\|G_F)=\tfrac12\log\big((2\pi\ee)^d\det\Sigma\big)-S[F].
\end{equation}
A density has positive definite covariance whenever the latter exists. Equation~\eqref{eq:flatUP} follows for $d=2$.

\emph{The harmonics that determine covariance.}
Define the raw complex moments
\begin{equation}\label{eq:NMdef}
 \mu_j=\E\kappa_j,\quad
 N_{jk}=\tfrac12\E(\kappa_j\bar\kappa_k),\quad
 M_{jk}=\tfrac12\E(\kappa_j\kappa_k),\quad
 M_j=M_{jj}=\E[J_j\ee^{2\ii\Theta_j}].
\end{equation}
In particular, $N_{jj}=\abar_j$. Writing out the products yields
\begin{align*}
 \E p_jp_k&=\re(N_{jk}+M_{jk}), &\E q_jq_k&=\re(N_{jk}-M_{jk}),\\
 \E q_jp_k&=\im(N_{jk}+M_{jk}), &\E p_jq_k&=\im(M_{jk}-N_{jk}).
\end{align*}

Then, replacing $N,M$ by $N-\mu\mu^*/2,M-\mu\mu^\top/2$ gives the covariances. With $P_j=\abar_j-|\mu_j|^2/2$ and $Q_j=M_j-\mu_j^2/2$, the $j$th diagonal block is
\begin{equation}\label{eq:ublock}
 \Sigma_{jj}=\begin{pmatrix}P_j-\re Q_j&\im Q_j\\ \im Q_j&P_j+\re Q_j\end{pmatrix},
 \qquad u_j^2=\det\Sigma_{jj}=P_j^2-|Q_j|^2 .
\end{equation}

Hence, $u_j\le P_j\le\abar_j$, with $u_j=\abar_j$ exactly when $\mu_j=M_j=0$. Uniform phases maximize every area. A density proportional to $1+a\cos4\theta$ with $0<|a|<1$ does so as well. The entropy distinguishes these states.

\begin{proposition}[A two-mode counterexample]\label{prop:counterexample}
For $r(J_1,J_2)=\ee^{-J_1-J_2}$, let $F_a=r\,\phi_a(\theta_1)\phi_a(\theta_2)$ with $\phi_a=(1+a\cos2\theta)/(2\pi)$, $|a|<1$. Then,
\[
 \Sigma[F_a]=\bigoplus_{j=1}^2\diag(1-a/2,1+a/2),\qquad
 S[F_a]=2(1+\log(2\pi))-2k(a),
\]
where $k(a)=1-\sqrt{1-a^2}+\log[(1+\sqrt{1-a^2})/2]$.
At $a=1/2$ both areas equal $\sqrt{15}/4<1$ and $S[F_{1/2}]\simeq5.546478$. The uniform comparator has both areas equal to $1$ and entropy approximately $5.675754$. Both meet the floor $s=0$.
\end{proposition}
\begin{proof}
The first harmonic vanishes by antipodal symmetry and $M_j=a/2$. Independence gives the block diagonal covariance. Put $b=\sqrt{1-a^2}$ and $h=a/(1+b)$. Factoring $1+a\cos x=(1+b)|1+h\ee^{\ii x}|^2/2$ and integrating the absolutely convergent logarithmic series against $(1+a\cos x)/(2\pi)$ gives $\log[(1+b)/2]+ah=k(a)$. Apply \eqref{eq:chain}.
\end{proof}

The Lean example of Ma and Zhang \cite{Lean2026} refutes the minimum in \cite[Conjecture~3.22(ii)]{Dinov2026}. The common constraint is an entropy \emph{lower bound}. The two states have distinct entropies and distinct symplectic spectra. As $a\to0$, $k(a)\to0$, so the obstruction persists arbitrarily close to maximal entropy. The Lean result cited in \cite{Lean2026} concerns only the two-mode refutation. Throughout this study, we provide analytic proofs.

% \emph{What observations identify}
Suppose independent repetitions yield identically distributed, jointly calibrated Cartesian vectors $z^{(k)}$ with $\E|z|^2<\infty$. The sample versions of \eqref{eq:NMdef} converge almost surely by the strong law, since the products are integrable by Cauchy--Schwarz. Subtracting the sample means and using continuity gives consistent estimators of $u_j$, the symplectic eigenvalues, and their squared sum. Joint observations matter for the cross-mode blocks. Action-only observations cannot distinguish any two members of Proposition~\ref{prop:counterexample}. Moreover, even all second moments together do not determine entropy, as the fourth-harmonic example shows. Testing an entropy constraint requires additional distributional information or a separately justified lower bound on $S$.

\section{The exact centered region}\label{sec:center}

A state is centered when $\mu_j=0$ for every $j$. This condition is imposed after averaging over the actions. It allows the conditional mean at a given action to be nonzero. In this class decreasing $u_j$ is equivalent to increasing $|M_j|$. The entropy price of that moment can be computed separately in each mode.

Let $I_\nu$ denote the modified Bessel function and $A(x)=I_1(x)/I_0(x)$. For $\lambda\ge0$ and $\alpha\in\R/\pi\Z$ define
\begin{equation}\label{eq:extremizer}
 g_{\lambda,\alpha}(\theta\mid J)=
 \frac{\exp\{\lambda J\cos2(\theta-\alpha)\}}{2\pi I_0(\lambda J)}.
\end{equation}
The normalization is taken at each action. The first harmonic vanishes and the conditional second harmonic is $A(\lambda J)\ee^{2\ii\alpha}$. For exponential actions and $\alpha=0$ the Cartesian density
$\ee^{-J+\lambda(p^2-q^2)/2}/[2\pi I_0(\lambda J)]$ is smooth and strictly positive even at the origin. It gives smooth counterexamples for arbitrarily small positive entropy allowances.

\begin{lemma}[Cost of a weighted harmonic]\label{lem:range}
For a positive action with finite mean $\abar$, define
\begin{equation}\label{eq:bmc}
 b(\lambda)=\E\log I_0(\lambda J),\qquad m(\lambda)=\E[J A(\lambda J)],
 \qquad c(\lambda)=\lambda m(\lambda)-b(\lambda).
\end{equation}
Then, $b'=m$, and for $\lambda>0$,
$m'=\E[J^2 A'(\lambda J)]>0$ and $c'=\lambda m'$. The functions $m,c$ map $[0,\infty)$ continuously and strictly increasingly onto $[0,\abar)$ and $[0,\infty)$, respectively. The convex conjugate
\[
  \mathcal R(a)=\sup_{\lambda\ge0}\{\lambda a-b(\lambda)\},\qquad 0\le a<\abar ,
\]
is strictly increasing and strictly convex, with $\mathcal R(0)=0$, $\mathcal R(m(\lambda))=c(\lambda)$, and $\mathcal R(a)\uparrow\infty$ as $a\uparrow\abar$.
\end{lemma}
\begin{proof}
Under the density proportional to $\ee^{x\cos t}$ on the circle, $A$ is the mean of $\cos t$ and $A'$ is its strictly positive variance. The bounds $0\le\log I_0(x)\le x$ and $0\le A(x)<1$ justify the first derivative. The function $x^2 A'(x)$ is bounded, with limit $1/2$ at infinity by the Bessel asymptotics \cite[\S10.40]{DLMF}. On $\lambda\ge\lambda_0>0$ this gives an integrable constant bound on $J^2 A'(\lambda J)$. No second moment of $J$ is needed here. Dominated convergence gives $m\uparrow\abar$. The increasing function $d(x)=xA(x)-\log I_0(x)$ satisfies $d(0)=0$ and $d(x)=\frac12\log(2\pi x)-\frac12+O(x^{-1})$ at infinity. Thus $c=\E d(\lambda J)\uparrow\infty$ by monotone convergence. The unique maximizing multiplier is $m^{-1}(a)$, which equals $\mathcal R'(a)$ in the interior.
\end{proof}

\begin{theorem}[Attainable covariance areas]\label{thm:sharp}
Let $r$ be any joint action density satisfying the hypotheses of Section~\ref{sec:foundations}. Use the subscript $j$ on $m,c,b,\mathcal R$ for the marginal law of $J_j$. For each finite $s\le\Smax(r)$ the attainable vectors of centered states with $S[F]\ge s$ are exactly
\begin{equation}\label{eq:attainable}
 \mathcal A_s=\left\{u\in\prod_{j=1}^n(0,\abar_j]\ \bigg|\
 \sum_{j=1}^n \mathcal R_j\left(\sqrt{\abar_j^2-u_j^2}\right)\le D\right\},
 \qquad D=\Smax(r)-s .
\end{equation}
At a specified vector the least cost equals the sum on the left. The minimizing conditional laws are precisely the products
\begin{equation}\label{eq:product}
 \Phi^*(\theta\mid J)=\prod_jg_{\lambda_j,\alpha_j}(\theta_j\mid J_j),
 \qquad m_j(\lambda_j)=\sqrt{\abar_j^2-u_j^2},
\end{equation}
where the orientations are constant modulo $\pi$ and irrelevant for $\lambda_j=0$. At every point where the sum equals $D$, these are the only feasible phase laws. The actions may be dependent.

The minimum of $u_j$ alone is $\sqrt{\abar_j^2-m_j(c_j^{-1}(D))^2}$. If $D>0$, the separate minima for two distinct modes cannot occur in one state.
\end{theorem}
\begin{proof}
Let $\Phi_j$ be the conditional marginal given the entire action vector. Set $K_j=\E_r\KL(\Phi_j\|U_1)$. The chain rule gives
\[
 K=\sum_j K_j+\E_r\KL\left(\Phi\,\middle\|\,\prod_j\Phi_j\right).
\]
For any $\lambda\ge0$, choose $\alpha$ with $\ee^{-2\ii\alpha}M_j=|M_j|$. Integrating the log likelihood ratio in \eqref{eq:extremizer} gives
\begin{equation}\label{eq:gibbs-identity}
 \E_r\KL(\Phi_j\|g_{\lambda,\alpha})=K_j-\lambda|M_j|+b_j(\lambda).
\end{equation}
All terms are finite for a feasible state since $K_j\le D$ and $J_j$ is integrable. Absolute continuity implies $|M_j|<\abar_j$. At $\lambda_j=m_j^{-1}(|M_j|)$ we obtain the exact identity
\begin{equation}\label{eq:remainder}
 K-\sum_j \mathcal R_j(|M_j|)=\E_r\KL(\Phi\|\Phi^*)\ge0 .
\end{equation}
Centering converts $|M_j|$ into the square root in \eqref{eq:attainable}. Conversely, \eqref{eq:product} is centered and has the required second harmonics and cost. The equality conditions follow from zero relative entropy. To minimize one coordinate, strict monotonicity requires its cost to be $D$ and all other costs to vanish. Two such coordinates would require $2D$.
\end{proof}

Identity~\eqref{eq:remainder} is an information projection \cite{Csiszar1975}. It also describes the lower boundary in the coordinatewise order. When the sum is strictly below $D$ one can decrease a coordinate slightly. At equality any such decrease requires an increase elsewhere. Conditional independence of the phases at equality leaves the dependence of the actions intact. In particular, whenever $D>0$ one can choose all $\lambda_j$ small and positive so that every area is strictly below its phase-uniform value and the total cost is below $D$.

\emph{Exponential actions and the balanced minimum}.
For a thermal harmonic oscillator, measuring $J$ in units of $k_{\mathrm B}T/\omega_0$ gives the unit exponential density $\ee^{-J}$. In these units, the uniform-phase law is the standard bivariate Gaussian. Put $H_0=1+\log(2\pi)$.
\begin{corollary}[Balanced minimum]\label{cor:balanced}
If all action marginals are unit exponential, the smallest common value of $u_1=\cdots=u_n$ under the assumptions of Theorem~\ref{thm:sharp} is
\begin{equation}\label{eq:perdofnotation}
 C=D/n,\qquad \lambda_C=c^{-1}(C),\quad m_C=m(\lambda_C),\quad
 \ustar(C)=\sqrt{1-m_C^2}.
\end{equation}
All minimizers have the form \eqref{eq:product} with $\lambda_j=\lambda_C$. For independent actions $C=H_0-s/n$.
\end{corollary}
\begin{proof}
On the diagonal the cost is $n\mathcal R(\sqrt{1-u^2})$. The smallest feasible $u$ makes this expression equal to $D$.
\end{proof}

For a single exponential mode with entropy floor $H_0-C$, write $\uG(C)=\ee^{-C}$ for the Gaussian lower bound. We use the probability weight $w(J)=J\ee^{-J}$ and denote Euler's constant by $\gamma$.
\begin{theorem}[The centered envelope for exponential actions]
\label{thm:expcase}
\leavevmode
\begin{enumerate}[label=(\alph*)]
\item \emph{(Riccati identity)} For every $\lambda>0$,
\begin{equation}\label{eq:riccati}
  m(\lambda)=\lambda\bigl(1-\E_w[A(\lambda J)^{2}]\bigr),
  \qquad\text{hence}\qquad
  \lambda\bigl(1-m(\lambda)^{2}\bigr)-m(\lambda)
  =\lambda\Var_w\bigl(A(\lambda J)\bigr)>0 .
\end{equation}
\item \emph{(Slope)} $\ustar$ is differentiable on $(0,\infty)$ with
$\dfrac{\dd\log\ustar}{\dd C}=-\dfrac{m_C}{\lambda_C\,\ustar(C)^{2}}
\in(-1,0)$. Consequently, $C\mapsto\ustar(C)/\uG(C)$ is strictly
increasing.
\item \emph{(Small deficits)}
$\ustar(C)^{2}=1-2C+3C^{2}+O(C^{3})$ and
$\ustar(C)/\uG(C)=1+\tfrac12C^{2}+O(C^{3})$ as $C\downarrow0$.
\item \emph{(Large deficits)} As $\lambda\to\infty$,
$\lambda(1-m(\lambda)^{2})\to1$ and
$c(\lambda)=\tfrac12\log(2\pi\lambda)-\tfrac12(1+\gamma)
+O(\lambda^{-1}\log\lambda)$. Hence,
\begin{equation}\label{eq:limitratio}
  \lim_{C\to\infty}\frac{\ustar(C)}{\uG(C)}
  =\sqrt{2\pi}\,\ee^{-(1+\gamma)/2}=1.139205\ldots
\end{equation}
\item \emph{(Two-sided Gaussian comparison.)} For every $C>0$,
\begin{equation}\label{eq:twosided}
  \uG(C)\ <\ \ustar(C)\ <\ \sqrt{2\pi}\,\ee^{-(1+\gamma)/2}\,\uG(C).
\end{equation}
\end{enumerate}
\end{theorem}

\begin{proof}
(a) From $I_0'=I_1$ and $I_1'=I_0-I_1/x$ \cite[\S10.29]{DLMF},
$A'=1-A/x-A^{2}$, so $A+xA'=x(1-A^{2})$. Integrating by parts,
$m(\lambda)=\int_0^{\infty}J\ee^{-J}A(\lambda J)\,\dd J
=\int_0^{\infty}\ee^{-J}\bigl[A(x)+xA'(x)\bigr]_{x=\lambda J}\dd J
=\lambda\int_0^{\infty}J\ee^{-J}\bigl(1-A(\lambda J)^{2}\bigr)\dd J$.
Since $m=\E_w[A(\lambda J)]$, the second statement is the definition of
the variance, which is positive because $A(\lambda J)$ is not constant.
(b) By Lemma~\ref{lem:range}, $\dd(1-m^{2})/\dd\lambda=-2mm'$ and
$\dd c/\dd\lambda=\lambda m'$, so $\dd\ustar^{2}/\dd C=-2m/\lambda$. The
bounds follow from (a), and
$\dd\log(\ustar\ee^{C})/\dd C=1-m/(\lambda\ustar^{2})>0$.
(c) The derivatives of $\log I_0$ are cumulants of a bounded random
variable and hence bounded, so $b\in C^{\infty}[0,\infty)$ and termwise
integration of $\log I_0(x)=x^{2}/4-x^{4}/64+O(x^{6})$ gives
$b=\tfrac12\lambda^{2}-\tfrac38\lambda^{4}+O(\lambda^{6})$,
$m=\lambda-\tfrac32\lambda^{3}+O(\lambda^{5})$, and
$c=\tfrac12\lambda^{2}-\tfrac98\lambda^{4}+O(\lambda^{6})$. Eliminating
$\lambda$ gives the expansion of $\ustar^{2}=1-m^{2}$, and
$\uG^{2}=1-2C+2C^{2}+O(C^{3})$.

(d) The function $x(1-A(x))$ is bounded and tends to $\tfrac12$
\cite[\S10.40]{DLMF}, so
$\lambda(1-m)=\int_0^{\infty}\ee^{-J}(\lambda J)(1-A(\lambda J))\,\dd J
\to\tfrac12$ by dominated convergence, and $1+m\to2$. With
$d(x)=xA(x)-\log I_0(x)$ put
$R(x)=d(x)-\tfrac12\log(2\pi x)+\tfrac12$. Then,
$|R(x)|\le C_0(1+|\log x|)$ for $x\le1$ and $|R(x)|\le C_0/x$ for
$x\ge1$. Splitting the integral at $J=1/\lambda$,
$\int_0^{\infty}\ee^{-J}|R(\lambda J)|\,\dd J
=O(\lambda^{-1}\log\lambda)$, and
$\int_0^{\infty}\ee^{-J}\log J\,\dd J=-\gamma$ gives the expansion of
$c$. Therefore, $\log\lambda_C=2C-\log(2\pi)+1+\gamma+o(1)$ and
$\ustar(C)^{2}=(1+o(1))/\lambda_C=(1+o(1))\,2\pi\,\ee^{-(1+\gamma)}
\ee^{-2C}$.
(e) $\ustar(0)/\uG(0)=1$, the ratio is strictly increasing by (b), and
its limit is \eqref{eq:limitratio}.
\end{proof}

For example, take two independent actions and $s=0$. Monotonicity and the interval calculation in Appendix~\ref{sec:cert} give
\begin{equation}\label{eq:floor-zero}
 \begin{aligned}
 227.242942&<\lambda_{H_0}<227.242943,\\
 0.066462652&<\ustar(H_0)<0.066462653,\qquad
 1.13514678<\ustar(H_0)/\uG(H_0)<1.13514679 .
 \end{aligned}
\end{equation}
The single-coordinate minimum at this floor is $\ustar(2H_0)$. It is strictly smaller because the entire deficit can be allocated to one mode.

\emph{Stability and the sharp exponent.}
For a phase law $\phi$ of one mode with exponential action law write
$\rho_\phi(\theta,J)=\ee^{-J}\phi(\theta\mid J)$,
$M[\phi]=\E[J\ee^{2\ii\Theta}]$, and $u[\phi]$ for the covariance area.

\begin{theorem}[Stability of the centered minimum]\label{thm:stability}
Fix $C>0$ and let $\lambda=\lambda_C$, $m=m_C$, $\ustar=\ustar(C)$. Let
$\phi$ be a phase law with $\E\kappa=0$ and $K[\phi]\le C$, let $\alpha$
satisfy $\ee^{-2\ii\alpha}M[\phi]=|M[\phi]|$, and put $u=u[\phi]$,
$\sigma=C-K[\phi]\ge0$. Then
\begin{equation}\label{eq:deficit}
  \mathcal D:=\int_0^{\infty}\ee^{-J}\,\KL\bigl(\phi(\cdot\mid J)\,
  \big\|\,g_{\lambda,\alpha}(\cdot\mid J)\bigr)\,\dd J
  =\frac{\lambda\,(u^{2}-\ustar^{2})}{m+\sqrt{1-u^{2}}}-\sigma .
\end{equation}
Consequently,
\begin{enumerate}[label=(\alph*)]
\item The entropy slack is controlled by the area deficit,
$\sigma\le\lambda(u^{2}-\ustar^{2})/m\le2\lambda(u-\ustar)/m$.
\item $\TV(\rho_\phi,\rho_{g_{\lambda,\alpha}})\le\sqrt{\mathcal D/2}
\le\sqrt{\lambda(u-\ustar)/m}$, and for $n$ independent copies
$\TV(\rho_\phi^{\otimes n},\rho_{g_{\lambda,\alpha}}^{\otimes n})
\le\sqrt{n\mathcal D/2}$.
\item With $t(J)=\TV(\phi(\cdot\mid J),g_{\lambda,\alpha}(\cdot\mid J))$
and any $v\in L^{2}(\ee^{-J}\dd J)$,
$\int\ee^{-J}|v|\,t\,\dd J\le\|v\|_{2}\sqrt{\mathcal D/2}$. In particular,
$\int J\ee^{-J}t\,\dd J\le\sqrt{\mathcal D}$, and
$\int J\ee^{-J}t^{2}\,\dd J\le z(1+\log(1/z))$ with
$z=\min\{\mathcal D/2,1\}$, read as $0$ when $z=0$.
\end{enumerate}
\end{theorem}

\begin{proof}
By \eqref{eq:gibbs-identity} with $n=1$,
$\mathcal D=K[\phi]-\lambda|M[\phi]|+b(\lambda)$, and
$b(\lambda)=\lambda m-C$, so $\mathcal D=\lambda(m-|M[\phi]|)-\sigma$.
Since $\phi$ is centered, $|M[\phi]|=\sqrt{1-u^{2}}$ and
$m-|M|=(u^{2}-\ustar^{2})/(m+|M|)$, which is \eqref{eq:deficit}.
(a) follows from $\mathcal D\ge0$ and $u,\ustar\le1$. (b) is Pinsker's
inequality $\TV^{2}\le\tfrac12\KL$ \cite{CoverThomas}, applied to
$\rho_\phi$ and to the product, for which the relative entropy is
$n\mathcal D$ because the action laws coincide. (c) Pinsker's inequality
on each fiber gives $\int\ee^{-J}t^{2}\le\mathcal D/2$.
The first two
bounds follow by the Cauchy--Schwarz inequality and
$\int J^{2}\ee^{-J}\dd J=2$, and the last by maximizing
$\int J\ee^{-J}t^{2}$ subject to $0\le t\le1$ and
$\int\ee^{-J}t^{2}\le z$, which places $t=1$ on $\{J\ge\log(1/z)\}$.
\end{proof}

Therefore, a small area deficit forces both saturation of the entropy floor and
convergence to the Gibbs family modulo orientation, with the square root
of the deficit controlling the total-variation distance. The exponent
cannot be improved.

\begin{theorem}[Optimality of the square-root exponent]
\label{thm:sharpexponent}
Fix $\lambda>0$, set $m=m(\lambda)$ and $\ustar=\ustar(c(\lambda))$, and let $E_0=(0,1)$, $E_1=[1,\infty)$,
$a_i=\int_{E_i}J\ee^{-J}A(\lambda J)\,\dd J$,
$b_i=\int_{E_i}\ee^{-J}A(\lambda J)\,\dd J$, $i=0,1$. For
$0<|\epsilon|<\pi/2$ let $\phi_\epsilon(\theta\mid J)
=g_{\lambda,\epsilon\mathbf 1_{E_1}(J)}(\theta\mid J)$, the Gibbs phase
law rotated by $\epsilon$ on the action range $J\ge1$ only. Then
$\phi_\epsilon$ is centered, $K[\phi_\epsilon]=c(\lambda)$ exactly, and
\begin{equation}\label{eq:Qeps}
  u[\phi_\epsilon]^{2}-\ustar^{2}=4a_0a_1\sin^{2}\epsilon,\qquad
  \min(b_0,b_1)\,|\sin\epsilon|\ \le\
  \inf_{\alpha}\TV\bigl(\rho_{\phi_\epsilon},
  \rho_{g_{\lambda,\alpha}}\bigr)\ \le\ \frac{2\lambda}{\ee}\,|\epsilon| .
\end{equation}
Hence, no bound of the form
$\inf_\alpha\TV(\rho_\phi,\rho_{g_{\lambda,\alpha}})
\le\mathrm{const}\,(u[\phi]-\ustar)^{\gamma'}$ with $\gamma'>\tfrac12$
holds near the minimum, even on the entropy constraint itself, and the
same is true for independent copies.
\end{theorem}

\begin{proof}
Rotation changes neither $\pi$-periodicity nor the relative entropy with
respect to the uniform law, so $\phi_\epsilon$ is centered with cost
$c(\lambda)$. Since
$\int\ee^{2\ii\theta}g_{\lambda,\alpha}\,\dd\theta
=A(\lambda J)\ee^{2\ii\alpha}$,
$M[\phi_\epsilon]=a_0+a_1\ee^{2\ii\epsilon}$ and
$|M[\phi_\epsilon]|^{2}=m^{2}-4a_0a_1\sin^{2}\epsilon$, which gives the
first identity. For two densities on the circle the second harmonics
differ by at most twice the total variation.
Applying this on each fiber
and integrating,
$\TV(\rho_{\phi_\epsilon},\rho_{g_{\lambda,\alpha}})
\ge\tfrac12\bigl(b_0|1-\ee^{2\ii\alpha}|
+b_1|\ee^{2\ii\epsilon}-\ee^{2\ii\alpha}|\bigr)
\ge\tfrac12\min(b_0,b_1)|1-\ee^{2\ii\epsilon}|$, uniformly in $\alpha$.
For the upper bound, $\int|\partial_\alpha g_{\lambda,\alpha}|\,
\dd\theta\le2\lambda J$, so
$\TV(\rho_{\phi_\epsilon},\rho_{g_{\lambda,0}})
\le\lambda|\epsilon|\int_1^{\infty}J\ee^{-J}\dd J=2\lambda|\epsilon|/\ee$.
Finally, $u-\ustar\le(u^{2}-\ustar^{2})/(2\ustar)$,
the distance is at
least $\min(b_0,b_1)\sqrt{\ustar/(2a_0a_1)}\,\sqrt{u-\ustar}$, and a
projection onto one copy does not increase the total variation.
\end{proof}

\section{Optimization with an unrestricted mean}\label{sec:free}
Translation can center an arbitrary planar distribution, but generally changes its action law. In a single mode with action mean $\abar$, the quantity to minimize is
\begin{equation}\label{eq:G}
 G(\mu,M)=u^2=P^2-|Q|^2,\qquad
 P=\abar-|\mu|^2/2,\quad Q=M-\mu^2/2 .
\end{equation}
For $J\sim\mathrm{Exp}(1)$ let
$\ustarstar(C)=\inf\{u[\phi]\mid K[\phi]\le C\}$.
First, we show that a displacement can decrease the area even at exactly the same entropy, and then, we characterize the conditional laws that attain the infimum.

\emph{A descending direction at constant entropy}.
\begin{theorem}[Centered minimizers are saddle points]\label{thm:saddle}
For every $\lambda>0$ there is a smooth family of phase laws
$\phi^{(t)}$, $|t|<t_0$, with $\phi^{(0)}=g_{\lambda,0}$,
$K[\phi^{(t)}]=c(\lambda)$ for all $t$, mean
$\E\kappa=t(1+m(\lambda))+O(t^{3})$, and
\begin{equation}\label{eq:saddle}
  u[\phi^{(t)}]^{2}=\bigl(1-m(\lambda)^{2}\bigr)
  -\bigl(1+m(\lambda)\bigr)\Var_w\bigl(A(\lambda J)\bigr)\,t^{2}
  +O(t^{4}).
\end{equation}
In particular $\ustarstar(C)<\ustar(C)$ for every $C>0$.
\end{theorem}

\begin{proof}
Consider the phase laws proportional to
$\exp\{t\sqrt{2J}\cos\theta+\lambda'J\cos2\theta\}$, i.e., to
$\exp\{tp+\lambda'(p^{2}-q^{2})/2\}$, and let
$B(t,\lambda')=\int_0^{\infty}\ee^{-J}\log\bigl[\tfrac1{2\pi}
\int\ee^{t\sqrt{2J}\cos\theta+\lambda'J\cos2\theta}\dd\theta\bigr]
\dd J$. The derivatives of the inner logarithm are fiberwise cumulants of
$\sqrt{2J}\cos\theta$ and $J\cos2\theta$ and are bounded by polynomials
in $J$, so $B$ is smooth, with $\partial_tB=\E\,p=:\mu$,
$\partial_{\lambda'}B=\re M=:M$, and cost
$K=t\,\partial_tB+\lambda'\partial_{\lambda'}B-B$.

Note that $m$ without an argument denotes $m(\lambda)$ on the constant-cost path. The substitution
$\theta\mapsto\theta+\pi$ shows that $B$ is even in $t$. At $t=0$,
$\partial_t^{2}B=\E[2J\cos^{2}\Theta]=1+m(\lambda')$. Hence,
$B=b(\lambda')+\tfrac12t^{2}(1+m(\lambda'))+O(t^{4})$,
$\mu=t(1+m(\lambda'))+O(t^{3})$, $M=m(\lambda')+\tfrac12t^{2}m'(\lambda')
+O(t^{4})$, and
$K=c(\lambda')+\tfrac12t^{2}\bigl(1+m(\lambda')+\lambda'm'(\lambda')\bigr)+O(t^{4})$. Since
$\partial_{\lambda'}K=\lambda m'(\lambda)>0$ at $(0,\lambda)$, the
implicit function theorem gives a smooth even function $\lambda'(t)$ with
$K\equiv c(\lambda)$ and
$\lambda'(t)-\lambda=-\tfrac12t^{2}(1+m+\lambda m')/(\lambda m')
+O(t^{4})$. Substituting,
$M=m-\tfrac12t^{2}(1+m)/\lambda+O(t^{4})$. With $\mu$ and $M$ real,
$G=(1-M)(1+M-\mu^{2})$, and expanding,
\[
  G=(1-m^{2})+t^{2}(1+m)\Bigl[\frac{m}{\lambda}-(1-m^{2})\Bigr]+O(t^{4})
  =(1-m^{2})-t^{2}(1+m)\Var_w(A(\lambda J))+O(t^{4})
\]
by the Riccati identity \eqref{eq:riccati}.
\end{proof}

The action-dependent rotation in Theorem~\ref{thm:sharpexponent} gives the ascending direction on the same entropy level. These two paths establish the saddle property. At $C=0$ the only feasible phase law is uniform.

\emph{The conditional exponential family.}
Write $f=(\sqrt{2J}\cos\theta,\sqrt{2J}\sin\theta,J\cos2\theta,J\sin2\theta)$ and $x[\phi]=\E f=(\re\mu,\im\mu,\re M,\im M)$. For $a\in\R^4$ define
\begin{equation}\label{eq:twoharmonic}
 \psi_a(J)=\log\E_{U_1}\ee^{a\cdot f},\qquad
 \phi_a(\theta\mid J)=\frac{\ee^{a\cdot f-\psi_a(J)}}{2\pi},\qquad B(a)=\E_r\psi_a(J).
\end{equation}
Here the subscript on $\phi_a$ is a vector. Each fiber is a generalized von Mises law \cite{Gatto}. Equivalently these are the angular conditionals of planar Gaussians. Indeed, in $(p,q)$ order, take the precision matrix
$\begin{psmallmatrix}b-a_3&-a_4\\-a_4&b+a_3\end{psmallmatrix}$
with $b>\sqrt{a_3^2+a_4^2}$ and the linear coefficient $(a_1,a_2)$. The radial term $-bJ$ cancels in conditioning. Conversely, separating the trace of any Gaussian precision matrix gives this form.

\begin{lemma}[Matching the four moments]\label{lem:gibbsfamily}
For any action density of finite positive mean, $B$ is continuously differentiable and strictly convex, with $\nabla B(a)=x[\phi_a]$. Every phase density of finite cost has the same four moments as a unique $\phi_a$, and
\begin{equation}\label{eq:iprojection}
 \E_r\KL(\phi\|\phi_a)=K[\phi]-a\cdot x[\phi]+B(a).
\end{equation}
Consequently the matching $\phi_a$ has least cost among laws with those moments. The sublevel sets of $k(a)=K[\phi_a]$ are compact.
\end{lemma}
\begin{proof}
The bound $|f|\le\sqrt{2J}+J$ permits differentiation once by dominated convergence. Every nonzero linear combination of the coordinates of $f$ is a nonconstant trigonometric polynomial for $J>0$. Strict convexity holds on each fiber and hence after integration. Equation~\eqref{eq:iprojection} follows by taking logarithms.

For $x=x[\phi]$ minimize $B(a)-a\cdot x$. Along any sequence $a_i=t_i v_i$ with $t_i\to\infty$, $|v_i|=1$, pass to a subsequence with $v_i\to v$. Then
\[
 \frac{B(a_i)-a_i\cdot x}{t_i}\longrightarrow
 \E_r\max_\theta v\cdot f(\theta,J)-v\cdot x>0 .
\]
Indeed, the normalized log integral tends to the maximum on each circle, by integration over any neighborhood of a maximizer. Replacing $v_i$ by $v$ costs at most $|v_i-v|(\sqrt{2J}+J)$. The maximum is attained at only finitely many angles, whereas the given conditional law has a density. This proves coercivity. The unique critical point matches the moments, and \eqref{eq:iprojection} proves minimality.

Along each nonzero ray $tv$, $k(tv)$ increases continuously from zero to infinity. The fiberwise derivative for $t>0$ is $t\Var_{\phi_{tv}}(v\cdot f)>0$. The conditional probabilities concentrate on the finite maximizing set, so their relative entropies diverge by coarse graining into small neighborhoods of that set and their complements. Fatou's lemma gives divergence after averaging. Continuity follows from $k(a)=a\cdot\nabla B(a)-B(a)$. If a sublevel set contained an unbounded sequence $t_i v_i$ as above, monotonicity would put every $Tv$ in the same set, a contradiction.
\end{proof}

\begin{theorem}[Existence, saturation, and alignment]\label{thm:unrestricted}
For a single mode with any fixed action density of finite positive mean and any finite $C>0$, the minimum over $K\le C$ is attained. Every minimizer has $K=C$ and is of the form \eqref{eq:twoharmonic} with
\begin{equation}\label{eq:KKT}
 a_1+\ii a_2=\eta(P\mu-Q\bar\mu),\qquad a_3+\ii a_4=\eta Q,\qquad \eta>0 .
\end{equation}
For a unit exponential action,
\begin{equation}\label{eq:strict}
 \ee^{-C}<\ustarstar(C)<\ustar(C).
\end{equation}
\end{theorem}
\begin{proof}
Moment matching reduces minimization of $G$ to the compact set $\{a\mid k(a)\le C\}$, proving existence. The set of feasible moments is convex by mixing the conditional densities and using convexity of $K$. At a minimizer $x_*$, differentiation along each feasible segment shows that $x_*$ maximizes $v\cdot x$ for $v=-\nabla G(x_*)$. With the real inner product on $\C^2$ one has
\[
 v=2(P\mu-Q\bar\mu,Q).
\]
Since $P>0$, the only stationary point has $\mu=M=0$ and $u=\abar$. A small positive multiplier in \eqref{eq:extremizer} gives $u<\abar$, so $v\ne0$.

Choose $t>0$ with $k(tv)=C$. By \eqref{eq:iprojection}, for any feasible law,
\[
 t\,v\cdot(x[\phi_{tv}]-x[\phi])
   = C-K[\phi]+\E_r\KL(\phi\|\phi_{tv})\ge0 .
\]
Equality at $x_*$ forces $\phi=\phi_{tv}$ and $K=C$. This proves \eqref{eq:KKT} with $\eta=2t$. The argument uses a supporting linear functional and requires only one action moment.

For the exponential case, the upper inequality follows from Theorem~\ref{thm:saddle}. Equality in the lower bound would require a Gaussian by \eqref{eq:gauss}. If its principal variances are $v_i>0$ and its squared mean components are $x_i$, the negative log derivative of the Laplace transform of $J$ gives
\[
 \tfrac12\sum_{i=1}^2
 \left(\frac{v_i}{1+v_i z}+\frac{x_i}{(1+v_i z)^2}\right)=\frac1{1+z},\qquad z>0 .
\]
In this rational identity, the nonnegative double-pole coefficients force $x_i=0$, and the simple poles force $v_1=v_2=1$. This standard Gaussian has $K=0$, contrary to saturation.
\end{proof}

\begin{corollary}[When a Hessian is available]\label{cor:moments}
A second differentiation gives $\nabla^2 B=\E_r\Cov_{\phi_a}(f\mid J)\succ0$ if $\E_r J^2<\infty$, by domination by $2J+J^2$. All moments suffice for smoothness by the analogous cumulant bounds. Finite mean alone does not justify this step. The density $\tfrac32(1+J)^{-5/2}$ has mean $2$, finite entropy, and infinite second moment. Since $\log I_0(tJ)/t^2\to J^2/4$, Fatou's lemma gives $B(te_3)/t^2\to\infty$. The supporting argument avoids this obstruction. The saddle assertion and the Gaussian comparisons in \eqref{eq:strict} use the exponential law.
\end{corollary}

\section{Small entropy deficits}\label{sec:small}
The leading cost of fixing the action law is unusually small when the mean is free. To find it we compare a state with a Gaussian in two ways. Assigning the Gaussian's angular conditionals to the prescribed action law gives an upper bound. Taking the action marginal of the Gaussian with matching Cartesian moments gives a lower bound.

\begin{proposition}[Two radial comparisons]\label{prop:neargauss}
Let $r_0(J)=\ee^{-J}$ for $J>0$. For $F=r_0\phi$ of finite cost let $G_F$ be its moment-matched Gaussian, and denote the action density of a Gaussian $G$ by $r_G$. Then,
\begin{equation}\label{eq:radial}
 \KL(r_0\|r_{G_F})\le\KL(F\|G_F)=\log u[F]+K[\phi].
\end{equation}
If $\phi$ is the angular conditional of $G$, then also
\begin{equation}\label{eq:neargauss}
 \log u[F]+K[\phi]\le\KL(F\|G)=\KL(r_0\|r_G).
\end{equation}
\end{proposition}
\begin{proof}
Use the chain rule for the map $z\mapsto J$ and \eqref{eq:gauss}. The equality on the right of \eqref{eq:neargauss} follows from identical conditional laws. The difference $\KL(F\|G)-\KL(F\|G_F)$ equals $\KL(G_F\|G)$ since $\log(G_F/G)$ is quadratic.
\end{proof}

\emph{A uniform expansion of the Gaussian action density.}
In the principal axes of $G$, we set $v_i=1-d_i>0$ for the variances and $x_i\ge0$ for the squared mean components. The condition $\E_G J=1$ reads
\[
 h=d_1+d_2=x_1+x_2,\qquad
 T_\ell=\sum_{i=1}^2(d_i^\ell-\ell x_i d_i^{\ell-1}),\qquad T_1=0 .
\]
Set $R=r_G/r_0$ and $\rho=\max_i\{|d_i|,x_i\}$. The ordinary Laguerre polynomials $L_j$ have generating function
\[
 \sum_{j\ge0}L_j(J)z^j=(1-z)^{-1}\exp[-Jz/(1-z)] .
\]
They are orthonormal for $r_0\,\dd J$, as follows by integrating the product of two such series to obtain $(1-zw)^{-1}$ \cite[\S\S18.3, 18.12]{DLMF}.

\begin{lemma}[Radial coefficients and remainder]\label{lem:lag}
Let $b_j=\int_0^\infty L_j r_G\,\dd J$. For $z$ near zero,
\begin{equation}\label{eq:gen}
 \sum_{j\ge0} b_j z^j
 =\prod_{i=1}^2\frac{\exp[-x_i z/(2(1-d_i z))]}{\sqrt{1-d_i z}}
 =\exp\left(\sum_{\ell\ge1}\frac{T_\ell}{2\ell}z^\ell\right).
\end{equation}
In particular,
\[
 b_1=0,\qquad b_2=T_2/4,\qquad b_3=T_3/6,\qquad b_4=T_4/8+T_2^2/32.
\]
Fix $\eta=1/16$. Uniformly for sufficiently small $\rho$ and all $J\ge0$,
\begin{equation}\label{eq:major}
 R(J)=1+\sum_{j=2}^4 b_j L_j(J)+O(\rho^5\ee^{\eta J}),\qquad R(J)\ge c_0\ee^{-\eta J}
\end{equation}
for a constant $c_0>0$. If $\rho=O(y)$ and $b_2,b_3=O(y^4)$ as $y\downarrow0$, then
\begin{equation}\label{eq:lagkl}
 \KL(r_0\|r_G)=\tfrac12(b_2^2+b_3^2+b_4^2)+O(y^{10}).
\end{equation}
\end{lemma}
\begin{proof}
Taking the Gaussian expectation of the generating function and completing two squares gives \eqref{eq:gen}. Integrability near $z=0$ follows from the Gaussian exponential moment of $J$ near zero. The coefficients $b_j$ are homogeneous of degree $j$ in $(d_1,d_2,x_1,x_2)$.

To justify control on the entire half-line, put $e_1(\theta)=\cos\theta$, $e_2(\theta)=\sin\theta$. Averaging the likelihood over both coordinate signs gives
\begin{equation}\label{eq:cosh}
 R(J)=\frac{\exp[-\frac12\sum_i x_i/v_i]}{\sqrt{v_1v_2}}
 \E_{U_1}\left[
  \ee^{-J\sum_i (v_i^{-1}-1)e_i^2}
  \prod_{i=1}^2\cosh\!\left(\frac{\sqrt{2Jx_i}\,e_i}{v_i}\right)\right].
\end{equation}
For $\rho>0$ write $d_i=\rho D_i$, $x_i=\rho X_i$, and replace $\rho$ by a complex variable $w$. The even series for each hyperbolic cosine removes the square roots of $w$. Choose the analytic square roots of $v_i$ that equal one at zero. For $|w|\le\delta<1/2$ the prefactor is bounded, the quadratic exponential has modulus at most $\ee^{K\delta J}$, and the hyperbolic factors together are bounded by $\ee^{K\sqrt{\delta J}}$. The constant $K$ is uniform in $|D_i|,X_i\le1$. Since $K\sqrt{\delta J}\le\delta J+K^2/4$, a fixed sufficiently small $\delta$ gives a majorant $K'\ee^{\eta J}$. On the real interval $0\le\rho\le\delta/2$ both hyperbolic cosines are at least one. Reducing $\delta$ if necessary gives the lower bound in \eqref{eq:major}.

The coefficient of $w^j$ in \eqref{eq:cosh} is a polynomial of degree at most $j$ in $J$. The majorant allows coefficient extraction under integration against $r_0 L_k$ for every fixed $k$. By \eqref{eq:gen} and homogeneity these integrals vanish for $k\ne j$ and equal $b_j(D,X)$ for $k=j$. The polynomial is therefore $b_j(D,X)L_j$. Cauchy's estimates give the stated remainder, which is orthogonal to $L_0,\ldots,L_4$ by the exact coefficient identities.

Under the additional assumptions, $b_4=O(y^4)$ and $|R-1|\le K''y^4\ee^{\eta J}$. Taylor's theorem bounds the error in $-\log R+(R-1)-\tfrac12(R-1)^2$ by $|R-1|^3\max(1,R^{-3})/3$. Its $r_0$ integral is $O(y^{12})$ since $6\eta<1$. The linear term integrates to zero. Orthogonality makes the squared remainder contribute only $O(y^{10})$ to the quadratic term. This proves \eqref{eq:lagkl}.
\end{proof}

\begin{theorem}[Order of contact with the Gaussian bound]\label{thm:eighth}
For one unit exponential action,
\begin{equation}\label{eq:eighth}
 \log\frac{\ustarstar(C)}{\ee^{-C}}=\frac{C^8}{162}+O(C^9)
 \qquad(C\downarrow0).
\end{equation}
The relative excess has the same leading term.
\end{theorem}
\begin{proof}
\emph{Upper bound.}
Let $a=2+\sqrt3$ and take a Gaussian with
\begin{equation}\label{eq:threecumulant}
 (d_1,d_2,x_1,x_2)=(a\epsilon,\epsilon,\epsilon,a\epsilon),
 \qquad 0<\epsilon<1/a .
\end{equation}
The relation $a^2-4a+1=0$ gives $T_1=T_2=T_3=0$ and $T_4=-h^4/18$, where $h=(1+a)\epsilon$. Thus $b_4=-h^4/144$. Set $F_\epsilon=r_0\phi_\epsilon$, with $\phi_\epsilon$ the Gaussian's conditional phase density. Lemma~\ref{lem:lag} and \eqref{eq:neargauss} give
\[
 0\le \log u[F_\epsilon]+C(\epsilon)
 \le \frac{h^8}{2\cdot144^2}+O(h^{10}),\qquad C(\epsilon)=K[\phi_\epsilon].
\]
Any conditional Cartesian monomial of degree at most two has absolute expectation at most $1+2J$. Integrating \eqref{eq:major} against this weight times $r_0$ shows that the two sets of moments differ by $O(h^4)$. Hence $u[F_\epsilon]^2=(1-d_1)(1-d_2)+O(h^4)$, and $C(\epsilon)=h/2+O(h^2)$. The cost is continuous by \eqref{eq:twoharmonic} and Lemma~\ref{lem:gibbsfamily}. On a sufficiently short interval starting at zero it is bounded below by a positive multiple of $\epsilon$. The intermediate value theorem therefore realizes every small $C>0$ with $h=2C+O(C^2)$. This proves the upper bound with coefficient $2^8/(2\cdot144^2)=1/162$.

\emph{Lower bound.}
Let $F$ minimize at cost $C$, and apply the preceding notation to $G_F$. This Gaussian has $\E_{G_F}J=1$. By \eqref{eq:radial}, saturation, and the upper bound,
$\KL(r_0\|r_{G_F})=O(C^8)$. It follows that $b_2,b_3=O(C^4)$. Indeed, for $j=2,3$ Cauchy--Schwarz gives
\[
 |b_j|^2\le
 2\!\int L_j^2(r_{G_F}+r_0)\,\dd J
 \int(\sqrt{r_{G_F}}-\sqrt{r_0})^2\,\dd J .
\]
The first integral is uniformly bounded since $\sum_i(v_i+x_i)=2$. The second is bounded by $\KL(r_0\|r_{G_F})$ using $-\log z\ge2(1-\sqrt z)$. In particular $T_2,T_3=O(C^4)$.

The trace bound $2-h\ge2u[F]\ge2\ee^{-C}$ gives $0\le h=O(C)$. Put $d=\max_i|d_i|$. Since $d^2\le d_1^2+d_2^2=T_2+2\sum x_i d_i\le |T_2|+2hd$, we have $d=O(C)$. Thus $\rho=O(C)$. Using $u[F]^2=1-h+d_1d_2=\ee^{-2C+O(C^8)}$ now gives $h=2C+O(C^2)$.

For clarity set $p=d_1d_2$ and $r_1=x_1d_1+x_2d_2$. The identity $d_i^2=hd_i-p$ yields
\[
 T_2=h^2-2p-2r_1,\qquad T_3=h^3-3hr_1,\qquad
 T_4=h^4+2p^2-4(h^2-p)r_1 .
\]
Consequently, $r_1=h^2/3+O(C^3)$, $p=h^2/6+O(C^3)$, and $T_4=-h^4/18+O(C^5)$. This forces $b_4=-C^4/9+O(C^5)$ for any choice of minimizer at each cost. Dropping the two nonnegative squares in \eqref{eq:lagkl} yields
\[
 \log u[F]+C\ \ge\ \KL(r_0\|r_{G_F})
 \ \ge\ C^8/162-O(C^9),
\]
and combining the bounds proves Theorem \ref{thm:eighth}.
\end{proof}

The fourth radial coefficient is unavoidable once the first three have been suppressed to the required accuracy. The mean of the Gaussian in \eqref{eq:threecumulant} is oblique to its principal axes. Restricting the mean to one axis would exclude this construction.

\section{Large entropy deficits}\label{sec:large}
For a unit exponential action the radius $X=\sqrt{2J}$ has Rayleigh density $x\ee^{-x^2/2}$ on $(0,\infty)$. 
% A sequence with vanishing covariance area must concentrate along a line. 
After each ensemble is rotated so that its major covariance axis is fixed, a sequence with vanishing covariance area concentrates along that axis.
The radius law forces that line to pass through the origin, leaving only the sign of the limiting axial coordinate to be chosen. We first construct admissible states and then show that this description exhausts the possible limiting advantage of displacement.

Let $\sigma(y)=(1+\ee^{-y})^{-1}$ and $h_2(w)=-w\log w-(1-w)\log(1-w)$. For $a\ge0$ define
\begin{equation}\label{eq:lobeconstants}
 \begin{aligned}
 t_a&=\E[X\tanh(aX)],& \mathcal H(a)&=\E h_2(\sigma(2aX)),\\
 L_0&=\sqrt{2\pi}\,\ee^{-(1+\gamma)/2},&
 \kappa(a)&=L_0\ee^{-\mathcal H(a)}\sqrt{2(2-t_a^2)} .
 \end{aligned}
\end{equation}
In this section $\kappa(a)$ denotes a scalar ratio. The value $a=0$ corresponds to equally likely signs and gives $\kappa(0)=L_0$.

\emph{An upper bound from two angular lobes.}
Let $\varphi_{\mathrm N}$ and $\Phi_{\mathrm N}$ be the standard normal density and distribution function, and define
\[
 P(b)=2\Phi_{\mathrm N}(b)-1,\qquad
 \delta(b)=-\log P(b)+\frac{b\varphi_{\mathrm N}(b)}{P(b)},\qquad
 D_0=\int_0^\infty\delta(\pi\sqrt y)\,\dd y .
\]
A centered Gaussian truncated at $b$ standard deviations on both sides loses entropy $\delta(b)$, as follows by integrating its second moment by parts. Near zero $\delta(b)=O(1+|\log b|)$ and at infinity $\delta(b)=O((1+b)\ee^{-b^2/2})$ by the normal tail bound. In particular $D_0<\infty$.

\begin{proposition}[A finite-cost construction]\label{prop:deep}
For $\lambda>2D_0$ with $4\lambda t_a\ge a$, let
\[
 C_a(\lambda)=\tfrac12\log(8\pi\lambda)-\tfrac12(1+\gamma)-\mathcal H(a)+D_0/\lambda .
\]
For every $C\ge C_a(\lambda)$,
\begin{equation}\label{eq:deepexplicit}
 \ee^C\ustarstar(C)\le
 L_0\ee^{D_0/\lambda-\mathcal H(a)}
 \sqrt{2\left[2-\left(t_a-\frac{a}{4\lambda}\right)^2\right]} .
\end{equation}
In particular $\limsup_{C\to\infty}\ee^C\ustarstar(C)\le\kappa(a)$.
\end{proposition}
\begin{proof}
Given $J$, take an angle $V$ with a centered Gaussian law of variance parameter $s_J^2=(4\lambda J)^{-1}$ truncated to $(-\pi/2,\pi/2)$. Independently conditional on $J$, choose $\Theta=V$ with probability $\sigma(2aX)$ and $\Theta=V+\pi$ otherwise, modulo $2\pi$. The two supports are disjoint up to endpoints. The conditional entropy is the sum of the binary entropy and $\tfrac12\log(2\pi\ee s_J^2)-\delta(\pi\sqrt{\lambda J})$. Since $\E\log J=-\gamma$ and $\ee^{-J}\le1$,
\[
 K=\tfrac12\log(8\pi\lambda)-\tfrac12(1+\gamma)-\mathcal H(a)+
 \E\delta(\pi\sqrt{\lambda J})\le C_a(\lambda).
\]
The mean $\mu$ and harmonic $M$ are real, and truncation reduces the second moment. Thus, $\E(\cos kV\mid J)\ge1-k^2s_J^2/2$, which in turn gives
\[
 0\le 1-M\le \frac1{2\lambda},\qquad
 \mu\ge t_a-\E\frac{\tanh(aX)}{4\lambda X}\ge t_a-\frac a{4\lambda}\ge0 .
\]
Using $u^2=(1-M)(1+M-\mu^2)$ proves \eqref{eq:deepexplicit} at $C=C_a(\lambda)$. The map $C_a$ is strictly increasing on $(2D_0,\infty)$ and tends to infinity. For larger $C$ use the larger multiplier solving $C_a(\lambda')=C$. The right side of \eqref{eq:deepexplicit} is nonincreasing over this range. Taking $\lambda'\to\infty$ gives the assertion.
\end{proof}

% \emph{The matching lower bound}.
\begin{theorem}[Limit of the unrestricted ratio]\label{thm:limit}
For a single mode with a unit exponential action,
\begin{equation}\label{eq:limit}
 \lim_{C\to\infty}\ee^C\ustarstar(C)
  =\min_{a\ge0}\kappa(a)=:\kappa_{\min}.
\end{equation}
The minimum on the right occurs at a finite parameter. The interval calculation in Appendix~\ref{sec:cert} gives
$1.027168503719<\kappa_{\min}<1.027168503720$.
\end{theorem}
\begin{proof}
Choose costs $C_i\to\infty$ realizing the lower limit of the ratio and corresponding minimizers $F_i$. Rotate the axes of each distribution so that $Y_i$ is the coordinate of larger variance and $Z_i$ that of smaller variance. These rotations preserve the radius and the entropy. By Proposition~\ref{prop:deep}, $u[F_i]\to0$. Hence $\Var Z_i\le u[F_i]\to0$. The fixed law of $\sqrt{Y_i^2+Z_i^2}$ gives tightness and uniform integrability of all fixed powers of both coordinates. Along a subsequence $(Y_i,Z_i)$ converges weakly, with first and second moments, to $(Y,b)$ for some constant $b$.

The variable $\sqrt{Y^2+b^2}$ has the Rayleigh law, which assigns positive probability to every interval $(0,\epsilon)$. Therefore $b=0$ and $|Y|$ has precisely this law. By reflecting the first axis if necessary let $t=\E Y\ge0$. Then $0\le t\le\E X=\sqrt{\pi/2}$ and $\Var Y=2-t^2\ge2-\pi/2>0$.

Projecting \eqref{eq:gauss} onto the first coordinate and using saturation gives
\[
 \log(\ee^{C_i}u[F_i])\ge
 \KL\big(\law(Y_i)\,\big\|\,\mathcal N(\E Y_i,\Var Y_i)\big).
\]
Both arguments on the right converge weakly. Relative entropy is jointly lower semicontinuous, as is seen from
$\KL(P\|Q)=\sup_{f\in C_b(\R)}(\int f\,\dd P-\log\int\ee^f\,\dd Q)$ \cite{DupuisEllis}. Thus the lower limit of the logarithm is at least $\KL(\law(Y)\|\mathcal N(t,2-t^2))$.

Let $w(x)$ be the conditional probability of the positive sign given $|Y|=x$. Splitting the density on the two half-lines yields
\[
 t=\E[X(2w(X)-1)],\qquad
 S[Y]=S[X]+\E h_2(w(X)),\qquad S[X]=1-\tfrac12(\log2-\gamma).
\]
The function $t_a$ increases from zero to $\E X$ with derivative $\E[X^2\operatorname{sech}^2(aX)]>0$. If $t<\E X$, choose the unique $a$ with $t_a=t$. Relative entropy between the Bernoulli laws of parameters $w(X)$ and $\sigma(2aX)$ gives
\begin{equation}\label{eq:tangent}
 \E h_2(w(X))\le \mathcal H(a)-a(t-t_a)
\end{equation}
for every $a\ge0$, with equality for the indicated logistic sign law. At $t=\E X$ the sign is positive almost surely and $a=\infty$ gives the continuous endpoint. At the matching parameter this yields
\[
 \KL(\law(Y)\|\mathcal N(t,2-t^2))
 \ge \tfrac12\log[2\pi\ee(2-t^2)]-1+\tfrac12(\log2-\gamma)-\mathcal H(a)
 =\log\kappa(a).
\]

Finally, $\mathcal H'(a)=-a t'_a$, by differentiation of the binary entropy. In the mean coordinate,
\begin{equation}\label{eq:kder}
 \frac{\dd\log\kappa}{\dd t}=a-\frac{t}{2-t^2},\qquad t=t_a .
\end{equation}
This derivative is positive when $a\ge4$, since $\sqrt{\pi/2}/(2-\pi/2)<4$. Continuity gives a minimum on $[0,4]$. The resulting lower bound and Proposition~\ref{prop:deep} prove \eqref{eq:limit}.
\end{proof}

The argument determines a global limit while allowing more than one minimizing law at a fixed finite $C$. In particular, it gives no global optimality certificate for the individual numerical trials in Table~\ref{tab:trial}.

\emph{Finite entropy levels}.
The following calculation uses the three free coefficients $(a_1,a_2,a_3)$ in \eqref{eq:twoharmonic}, with $a_4=0$ by rotation. A nonzero numerical direction $v$ specifies an exact trial by scaling it to the unique $t>0$ satisfying $k(tv)=C$. This provides a feasible comparison without assuming convergence to a global minimizer. The entries are quadrature estimates. Appendix~\ref{sec:cert} describes the checks.

\begin{table}[htbp]
\centering\small
\caption{One unit exponential action. Each unrestricted trial area $\widehat u$ lies between the Gaussian bound and the centered minimum. The last column uses unrounded values. The coefficients specify the direction of a generalized von Mises law to the displayed precision.}\label{tab:trial}
\medskip
\setlength{\tabcolsep}{4.4pt}
\begin{tabular}{@{}rrrrrrrc@{}}
\toprule
$C$ & $a_1$ & $a_2$ & $a_3$ & $\ee^{-C}$ & $\widehat u$ & $\ustar$ & $\ee^C\widehat u-1$\\
\midrule
0.10 & 0.40064 & 0.23199 & 0.06572 & 0.904837 & 0.904837 & 0.907710 & $3.7\times 10^{-11}$ \\
0.25 & 0.64156 & 0.43577 & 0.19774 & 0.778801 & 0.778801 & 0.789412 & $2.9\times 10^{-8}$ \\
0.50 & 0.92647 & 0.81205 & 0.53351 & 0.606531 & 0.606532 & 0.628161 & $3.0\times 10^{-6}$ \\
0.75 & 1.15823 & 1.30434 & 1.07952 & 0.472367 & 0.472383 & 0.499683 & $3.4\times 10^{-5}$ \\
1.00 & 1.36382 & 1.97532 & 1.95381 & 0.367879 & 0.367942 & 0.396408 & $1.7\times 10^{-4}$ \\
1.25 & 1.55195 & 2.90299 & 3.34624 & 0.286505 & 0.286657 & 0.313406 & $5.3\times 10^{-4}$ \\
1.50 & 1.72519 & 4.19365 & 5.56187 & 0.223130 & 0.223411 & 0.246951 & $1.3\times 10^{-3}$ \\
1.75 & 1.88328 & 5.99390 & 9.09203 & 0.173774 & 0.174200 & 0.194014 & $2.4\times 10^{-3}$ \\
2.00 & 2.02467 & 8.50492 & 14.73105 & 0.135335 & 0.135896 & 0.152059 & $4.1\times 10^{-3}$ \\
2.50 & 2.25075 & 16.84710 & 38.30735 & 0.082085 & 0.082807 & 0.092930 & $8.8\times 10^{-3}$ \\
3.00 & 2.39854 & 32.71620 & 99.86901 & 0.049787 & 0.050491 & 0.056564 & $1.4\times 10^{-2}$ \\
\bottomrule
\end{tabular}
\end{table}
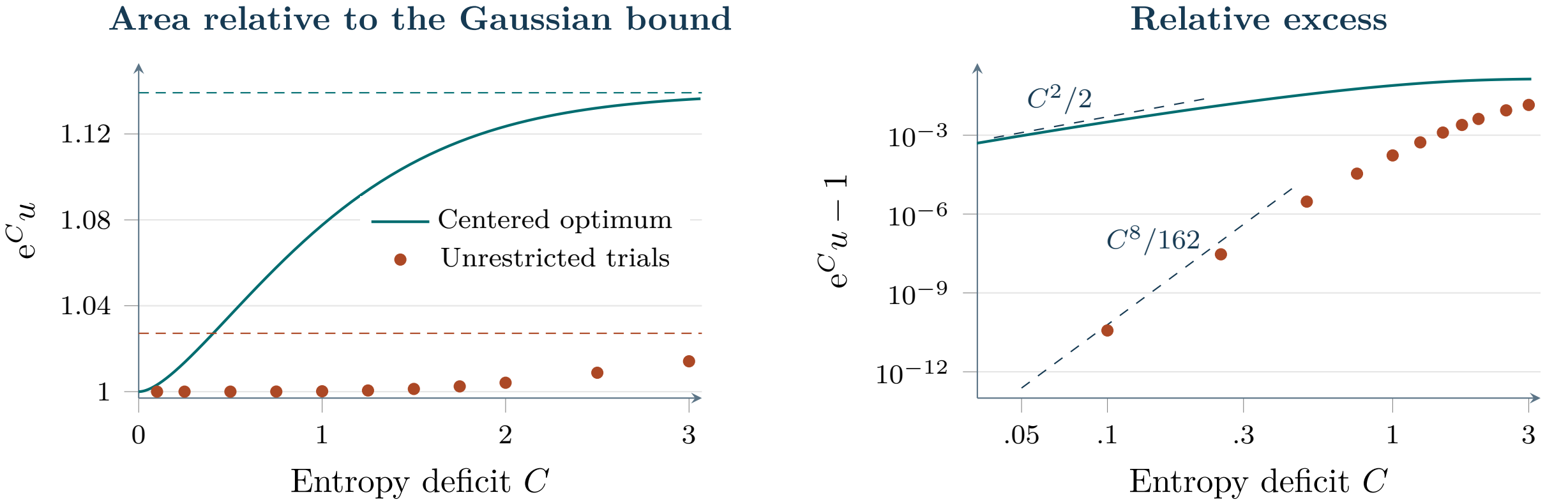
\begin{figure}[htbp]
\centering
\makebox[.49\linewidth][c]{\begin{tikzpicture}
\begin{axis}[width=.452\linewidth,height=5.05cm,axis lines=left,axis line style={draw=ink!70},
tick align=outside,tick label style={font=\scriptsize},label style={font=\small},
title style={font=\small\bfseries,text=ink},ymajorgrids,grid style={gray!20},clip=true,title={Area relative to the Gaussian bound},
xmin=0,xmax=3.07,ymin=.997,ymax=1.153,xtick={0,1,2,3},ytick={1,1.04,1.08,1.12},
xlabel={Entropy deficit $C$},ylabel={$\ee^C u$},legend style={font=\scriptsize,draw=none,fill=white,at={(.98,.47)},anchor=east}]
\addplot[sea,thick,no marks] coordinates {
(0,1) (0.00489320127,1.000011553) (0.00598985967,1.000017183) (0.00732509348,1.000025468)
(0.00894754239,1.000037599) (0.0109143706,1.000055252) (0.0132922089,1.000080761) (0.0161579939,1.000117331)
(0.019599618,1.000169291) (0.0237162871,1.000242391) (0.0286184785,1.000344113) (0.0344273871,1.000483992)
(0.0412737686,1.000673895) (0.0492961111,1.000928227) (0.0586381171,1.001264003) (0.0694455295,1.001700739)
(0.0818624024,1.002260125) (0.0960269786,1.002965453) (0.112067392,1.00384081) (0.130097447,1.004910059)
(0.150212738,1.006195695) (0.172487367,1.007717644) (0.196971458,1.009492105) (0.223689629,1.011530557)
(0.252640478,1.013838981) (0.283797098,1.01641739) (0.317108525,1.019259675) (0.352501988,1.022353772)
(0.389885779,1.025682132) (0.429152548,1.029222417) (0.470182803,1.032948388) (0.512848446,1.036830889)
(0.557016169,1.040838871) (0.602550588,1.044940392) (0.649317017,1.049103547) (0.697183835,1.053297284)
(0.746024418,1.057492088) (0.795718636,1.061660526) (0.846153945,1.065777641) (0.89722611,1.069821219)
(0.948839597,1.073771922) (1.00090771,1.077613322) (1.05335247,1.081331851) (1.10610438,1.084916672)
(1.15910199,1.088359508) (1.21229142,1.091654433) (1.26562582,1.094797641) (1.31906478,1.097787206)
(1.37257372,1.100622843) (1.42612335,1.103305675) (1.47968906,1.105838012) (1.53325042,1.108223145)
(1.58679067,1.110465157) (1.64029625,1.112568759) (1.69375639,1.114539135) (1.74716273,1.116381813)
(1.80050894,1.118102551) (1.85379047,1.11970724) (1.90700425,1.121201823) (1.96014843,1.122592223)
(2.01322222,1.123884292) (2.06622565,1.125083765) (2.11915946,1.126196219) (2.17202495,1.127227052)
(2.22482384,1.128181458) (2.2775582,1.129064416) (2.33023036,1.129880675) (2.38284282,1.130634755)
(2.4353982,1.131330941) (2.4878992,1.131973284) (2.54034857,1.132565606) (2.59274901,1.133111504)
(2.64510324,1.133614356) (2.69741391,1.134077328) (2.74968359,1.134503385) (2.80191478,1.134895296)
(2.8541099,1.135255645) (2.90627125,1.13558684) (2.95840105,1.135891122) (3.01050139,1.136170576)
(3.06257428,1.136427137)};
\addlegendentry{Centered optimum}
\addplot[rust,only marks,mark=*,mark size=1.6pt] coordinates {
(0.1,1) (0.25,1.000000029) (0.5,1.000002967) (0.75,1.000034397)
(1,1.000169835) (1.25,1.000532134) (1.5,1.001257286) (1.75,1.002449685)
(2,1.004146472) (2.5,1.008798684) (3,1.014136762)};
\addlegendentry{Unrestricted trials}
\addplot[sea,densely dashed,forget plot] coordinates {(0,1.139205057) (3.07,1.139205057)};
\addplot[rust,densely dashed,forget plot] coordinates {(0,1.027168504) (3.07,1.027168504)};
\end{axis}
\end{tikzpicture}}\hfill
\makebox[.49\linewidth][c]{\begin{tikzpicture}
\begin{loglogaxis}[width=.452\linewidth,height=5.05cm,axis lines=left,axis line style={draw=ink!70},
tick align=outside,tick label style={font=\scriptsize},label style={font=\small},
title style={font=\small\bfseries,text=ink},ymajorgrids,grid style={gray!20},clip=true,title={Relative excess},
xmin=.035,xmax=3.3,ymin=1e-13,ymax=.55,xtick={.05,.1,.3,1,3},xticklabels={.05,.1,.3,1,3},
ytick={1e-12,1e-9,1e-6,1e-3,1},xlabel={Entropy deficit $C$},ylabel={$\ee^C u-1$}]
\addplot[sea,thick,no marks] coordinates {
(0.00489320127,1.155336001e-05) (0.00598985967,1.718283777e-05) (0.00732509348,2.546849948e-05) (0.00894754239,3.759944156e-05)
(0.0109143706,5.525216151e-05) (0.0132922089,8.076101849e-05) (0.0161579939,0.0001173307187) (0.019599618,0.0001692914348)
(0.0237162871,0.0002423913751) (0.0286184785,0.0003441133656) (0.0344273871,0.0004839917221) (0.0412737686,0.0006738945517)
(0.0492961111,0.0009282267048) (0.0586381171,0.001264002571) (0.0694455295,0.00170073859) (0.0818624024,0.002260124789)
(0.0960269786,0.002965453464) (0.112067392,0.003840809636) (0.130097447,0.004910058585) (0.150212738,0.00619569528)
(0.172487367,0.007717643581) (0.196971458,0.009492105138) (0.223689629,0.01153055677) (0.252640478,0.01383898103)
(0.283797098,0.01641739034) (0.317108525,0.01925967481) (0.352501988,0.02235377234) (0.389885779,0.02568213168)
(0.429152548,0.0292224169) (0.470182803,0.03294838834) (0.512848446,0.0368308895) (0.557016169,0.04083887124)
(0.602550588,0.04494039247) (0.649317017,0.04910354749) (0.697183835,0.05329728392) (0.746024418,0.05749208786)
(0.795718636,0.06166052558) (0.846153945,0.0657776414) (0.89722611,0.0698212193) (0.948839597,0.07377192163)
(1.00090771,0.07761332198) (1.05335247,0.08133185067) (1.10610438,0.08491667151) (1.15910199,0.08835950772)
(1.21229142,0.09165443287) (1.26562582,0.09479764075) (1.31906478,0.09778720573) (1.37257372,0.1006228429)
(1.42612335,0.1033056752) (1.47968906,0.1058380121) (1.53325042,0.1082231446) (1.58679067,0.1104651572)
(1.64029625,0.1125687594) (1.69375639,0.1145391355) (1.74716273,0.1163818135) (1.80050894,0.1181025514)
(1.85379047,0.1197072405) (1.90700425,0.1212018226) (1.96014843,0.1225922227) (2.01322222,0.1238842925)
(2.06622565,0.125083765) (2.11915946,0.1261962191) (2.17202495,0.127227052) (2.22482384,0.1281814583)
(2.2775582,0.1290644156) (2.33023036,0.1298806748) (2.38284282,0.1306347548) (2.4353982,0.1313309405)
(2.4878992,0.1319732836) (2.54034857,0.1325656058) (2.59274901,0.1331115038) (2.64510324,0.1336143557)
(2.69741391,0.1340773282) (2.74968359,0.1345033852) (2.80191478,0.1348952959) (2.8541099,0.1352556447)
(2.90627125,0.1355868397) (2.95840105,0.1358911222) (3.01050139,0.1361705763) (3.06257428,0.1364271373)};
\addplot[rust,only marks,mark=*,mark size=1.6pt] coordinates {
(0.1,3.729527798e-11) (0.25,2.936946064e-08) (0.5,2.966614437e-06) (0.75,3.43972227e-05)
(1,0.0001698348343) (1.25,0.0005321341237) (1.5,0.001257285591) (1.75,0.002449684775)
(2,0.004146472476) (2.5,0.008798683804) (3,0.0141367617)};
\addplot[ink,dashed] coordinates {(.04,.0008) (.23,.02645)};
\addplot[ink,dashed] coordinates {(.05,2.41126543e-13) (.45,1.037970703e-05)};
\node[font=\scriptsize,ink] at (axis cs:.068,.023) {$C^2/2$};
\node[font=\scriptsize,ink] at (axis cs:.145,1e-7) {$C^8/162$};
\end{loglogaxis}
\end{tikzpicture}}
\caption{Effect of freeing the mean. The horizontal dashed lines at left are limiting ratios. The sloping dashed lines at right are the leading terms as $C\downarrow0$. Individual trial values are shown as points because the optimizer at intermediate deficits is unknown.}
\label{fig:compare}
\end{figure}

\section{Phase dynamics at fixed actions}\label{sec:fixedaction}
The equilibrium question is distinct from minimizing an area under an entropy floor. To see the difference, let $J$ have the fixed law $r$ and consider
\begin{equation}\label{eq:FP}
 \dd J=0,\qquad \dd\Theta_j=\omega_j(J)\,\dd\tau+\sqrt{2\varepsilon_j}\,\dd W_j,
 \qquad \varepsilon_j\ge0 ,
\end{equation}
with independent Brownian motions independent of the initial ensemble. For $\omega=\nabla H$, the drift is Hamiltonian in the indicated action--angle variables,
while the noise describes phase diffusion with unchanged actions. In a physical oscillator, rather than describing energy exchange with a heat bath, it models a fluctuating angular frequency in the white-noise limit.

\begin{theorem}[Diffusion and phase mixing]\label{thm:mixing}
Let $\alpha_k(\tau\mid J)=\E[\ee^{\ii k\cdot\Theta(\tau)}\mid J]$ for $k\in\Z^n$. Then
\begin{equation}\label{eq:transport}
 \alpha_k(\tau\mid J)=\alpha_k(0\mid J)
 \exp\!\left(\ii\tau k\cdot\omega(J)-\tau\sum_j\varepsilon_j k_j^2\right).
\end{equation}
The cost $K_\tau$ is nonincreasing. If every $\varepsilon_j>0$, the unique stationary density at the given $r$ is $rU_n$, and for $\tau>0$,
\begin{equation}\label{eq:rate}
 K_\tau\le\sum_j\log\vartheta(2\varepsilon_j\tau),\qquad
 K_\tau\le\ee^{-2\varepsilon_{\min}\tau}K_0,\qquad
 \vartheta(x)=\sum_{\ell\in\Z}\ee^{-x\ell^2},
\end{equation}
where $\varepsilon_{\min}=\min_j\varepsilon_j$. The first estimate includes $K_0=\infty$. The exponent in the second is optimal.

For $\varepsilon=0$, assume $\omega$ is $C^1$ on the open action domain and $\nabla(k\cdot\omega)\ne0$ almost everywhere for every nonzero integer vector $k$. Then $F_\tau$ converges weakly to $rU_n$ while $K_\tau=K_0$. In both convergence regimes $\Sigma(\tau)\to\bigoplus_j\abar_j I_2$.
\end{theorem}
\begin{proof}
Conditioning on $J$ gives \eqref{eq:transport} from the Gaussian increments. Conditional evolution is a translation followed by convolution with the product circle heat kernel. Relative entropy to $U_n$ is translation invariant and convex. This proves monotonicity, including when only some phases diffuse. For strictly positive rates, the kernel is everywhere positive at every positive time. Strict convexity gives strict decrease from a nonuniform finite-cost state, since no nonzero Fourier component vanishes in finite time. Stationarity forces every nonzero mode to vanish. This proves the fixed-point assertion of \cite[Conjecture~3.22]{Dinov2026} under positive diffusion in every angle.

Let $F_\tau=r\Phi_\tau$, then by Jensen's inequality and Parseval's identity on each torus,
\[
 \KL(\Phi_\tau\|U_n)\le\log\!\left((2\pi)^n\int\Phi_\tau^2\,\dd\theta\right)
 =\log\sum_{k\in\Z^n}|\alpha_k(\tau\mid J)|^2
 \le\sum_j\log\vartheta(2\varepsilon_j\tau).
\]
For positive times the conditional densities are smooth and strictly positive. Removing the translation and integrating by parts gives the circular de Bruijn identity
\[
 \frac{\dd}{\dd\tau}\KL(\Phi_\tau\|U_n)
 =-\sum_j\varepsilon_j\int\frac{|\partial_{\theta_j}\Phi_\tau|^2}{\Phi_\tau}\,\dd\theta.
\]
The sharp logarithmic Sobolev inequality on the circle \cite{Weissler1980,EmeryYukich1987} bounds the relative entropy by one half the Fisher information. Tensorization follows by iterating the entropy chain rule and using Cauchy--Schwarz to bound the Fisher information of each marginal by the corresponding joint term. Integration from $\tau_0>0$, monotonicity as $\tau_0\downarrow0$, and averaging over $J$ yield the second estimate. For initial density $U_n(1+b\cos\theta_j)$, $0<|b|<1$, in a slowest mode, the cost is asymptotic to $(b^2/4)\ee^{-2\varepsilon_{\min}\tau}$. This proves sharpness.

In the deterministic case a conditional translation conserves every conditional entropy. For any $g$ with $r g\in L^1$ and $k\ne0$, the pushforward of $r g\alpha_k(0\mid J)\,\dd J$ under $k\cdot\omega$ is absolutely continuous. Indeed, away from a null critical set the function is locally a coordinate, and countably many such charts suffice. The Riemann--Lebesgue lemma implies $\E_r[g\alpha_k(\tau\mid J)]\to0$. Approximate continuous test functions on compact action sets by trigonometric polynomials in the angles and use tightness of the fixed marginal to obtain weak convergence. Taking $g=\sqrt{2J_j}$ or $\sqrt{J_jJ_l}$ gives the covariance assertion by \eqref{eq:NMdef}. In the diffusive case the same moments converge by dominated convergence.
\end{proof}

\begin{example}[A nonlinear oscillator]\label{ex:closedform}
Let $H=\omega_0J+\omega_1J^2/2$, $r=\ee^{-J}$, and take the initial phase density $\phi_a$ of Proposition~\ref{prop:counterexample}. The mean stays zero. Since $\int_0^\infty J\ee^{-(1-2\ii\omega_1\tau)J}\,\dd J=(1-2\ii\omega_1\tau)^{-2}$, one obtains
\[
 u(\tau)^2=1-\frac{a^2\ee^{-8\varepsilon\tau}}{4(1+4\omega_1^2\tau^2)^2},
 \qquad S[F_\tau]=H_0-k(a\ee^{-4\varepsilon\tau}).
\]
For $\omega_1\ne0$ the area approaches $1$ even at zero diffusivity. At $\varepsilon=0$ the conditional phase profile merely rotates, so the entropy stays constant. An isochronous oscillator with $\omega_1=\varepsilon=0$ exhibits no relaxation of either quantity. These formulas give separate predictions for repeated joint measurements and for the measured phase distribution at fixed action.
\end{example}
\begin{figure}[htbp]
\centering
\makebox[.49\linewidth][c]{\begin{tikzpicture}
\begin{axis}[width=.452\linewidth,height=5.05cm,axis lines=left,axis line style={draw=ink!70},
tick align=outside,tick label style={font=\scriptsize},label style={font=\small},
title style={font=\small\bfseries,text=ink},ymajorgrids,grid style={gray!20},clip=true,title={Covariance area},xmin=0,xmax=5,ymin=.965,ymax=1.003,ytick={.97,.98,.99,1},
xlabel={Evolution time $\tau$},ylabel={$u(\tau)$},legend style={draw=none,fill=white,font=\scriptsize,at={(.98,.2)},anchor=east}]
\addplot[ink,thick,no marks] coordinates {
(0,0.9682458366) (0.0625,0.9687343039) (0.125,0.9701335919) (0.1875,0.9722645241)
(0.25,0.9748831066) (0.3125,0.9777365829) (0.375,0.9806074209) (0.4375,0.9833359856)
(0.5,0.9858235719) (0.5625,0.9880230898) (0.625,0.9899249693) (0.6875,0.9915434255)
(0.75,0.992905508) (0.8125,0.9940434599) (0.875,0.9949899488) (0.9375,0.995775428)
(1,0.9964269164) (1.0625,0.996967642) (1.125,0.9974171644) (1.1875,0.9977917298)
(1.25,0.9981047128) (1.3125,0.9983670628) (1.375,0.9985877156) (1.4375,0.9987739542)
(1.5,0.998931714) (1.5625,0.9990658368) (1.625,0.9991802787) (1.6875,0.999278279)
(1.75,0.999362497) (1.8125,0.9994351222) (1.875,0.9994979624) (1.9375,0.9995525153)
(2,0.9996000255) (2.0625,0.9996415306) (2.125,0.9996778988) (2.1875,0.9997098585)
(2.25,0.9997380232) (2.3125,0.999762911) (2.375,0.999784961) (2.4375,0.9998045462)
(2.5,0.9998219849) (2.5625,0.9998375489) (2.625,0.9998514716) (2.6875,0.9998639536)
(2.75,0.9998751677) (2.8125,0.9998852635) (2.875,0.9998943707) (2.9375,0.9999026017)
(3,0.9999100549) (3.0625,0.9999168157) (3.125,0.9999229592) (3.1875,0.9999285512)
(3.25,0.9999336494) (3.3125,0.9999383048) (3.375,0.9999425624) (3.4375,0.999946462)
(3.5,0.9999500387) (3.5625,0.9999533239) (3.625,0.9999563455) (3.6875,0.9999591281)
(3.75,0.9999616941) (3.8125,0.9999640631) (3.875,0.999966253) (3.9375,0.9999682796)
(4,0.9999701572) (4.0625,0.9999718988) (4.125,0.9999735158) (4.1875,0.9999750189)
(4.25,0.9999764173) (4.3125,0.9999777198) (4.375,0.9999789341) (4.4375,0.9999800671)
(4.5,0.9999811254) (4.5625,0.9999821146) (4.625,0.9999830402) (4.6875,0.999983907)
(4.75,0.9999847193) (4.8125,0.9999854812) (4.875,0.9999861964) (4.9375,0.9999868683)
(5,0.9999874999)};
\addlegendentry{$\varepsilon=0$}
\addplot[rust,thick,dashed,no marks] coordinates {
(0,0.9682458366) (0.0625,0.9695183966) (0.125,0.9716114895) (0.1875,0.9742950573)
(0.25,0.9773010868) (0.3125,0.9803788171) (0.375,0.9833315785) (0.4375,0.9860302534)
(0.5,0.9884084105) (0.5625,0.9904478937) (0.625,0.9921623706) (0.6875,0.9935831939)
(0.75,0.9947491286) (0.8125,0.9956998088) (0.875,0.9964720976) (0.9375,0.9970984204)
(1,0.9976063045) (1.0625,0.9980185787) (1.125,0.9983538833) (1.1875,0.9986272839)
(1.25,0.9988508793) (1.3125,0.9990343497) (1.375,0.9991854264) (1.4375,0.9993102831)
(1.5,0.9994138536) (1.5625,0.9995000871) (1.625,0.9995721518) (1.6875,0.9996325962)
(1.75,0.9996834762) (1.8125,0.9997264556) (1.875,0.9997628856) (1.9375,0.999793867)
(2,0.9998202996) (2.0625,0.999842922) (2.125,0.9998623418) (2.1875,0.9998790613)
(2.25,0.9998934965) (2.3125,0.9999059935) (2.375,0.9999168411) (2.4375,0.9999262808)
(2.5,0.9999345156) (2.5625,0.9999417162) (2.625,0.9999480268) (2.6875,0.9999535697)
(2.75,0.9999584487) (2.8125,0.999962752) (2.875,0.9999665551) (2.9375,0.9999699226)
(3,0.9999729099) (3.0625,0.9999755647) (3.125,0.999977928) (3.1875,0.9999800355)
(3.25,0.9999819178) (3.3125,0.9999836016) (3.375,0.9999851102) (3.4375,0.9999864637)
(3.5,0.9999876799) (3.5625,0.9999887742) (3.625,0.9999897601) (3.6875,0.9999906495)
(3.75,0.9999914529) (3.8125,0.9999921795) (3.875,0.9999928374) (3.9375,0.9999934337)
(4,0.9999939749) (4.0625,0.9999944666) (4.125,0.9999949138) (4.1875,0.9999953209)
(4.25,0.9999956919) (4.3125,0.9999960303) (4.375,0.9999963393) (4.4375,0.9999966217)
(4.5,0.9999968801) (4.5625,0.9999971166) (4.625,0.9999973333) (4.6875,0.9999975321)
(4.75,0.9999977145) (4.8125,0.9999978821) (4.875,0.9999980361) (4.9375,0.9999981778)
(5,0.9999983083)};
\addlegendentry{$\varepsilon=0.05$}
\end{axis}
\end{tikzpicture}}\hfill
\makebox[.49\linewidth][c]{\begin{tikzpicture}
\begin{axis}[width=.452\linewidth,height=5.05cm,axis lines=left,axis line style={draw=ink!70},
tick align=outside,tick label style={font=\scriptsize},label style={font=\small},
title style={font=\small\bfseries,text=ink},ymajorgrids,grid style={gray!20},clip=true,title={Fine-grained entropy},xmin=0,xmax=5,ymin=2.765,ymax=2.845,ytick={2.78,2.80,2.82,2.84},
xlabel={Evolution time $\tau$},ylabel={$S[F_\tau]$},legend style={draw=none,fill=white,font=\scriptsize,at={(.98,.2)},anchor=east}]
\addplot[ink,thick,no marks] coordinates {
(0,2.773238934) (0.0625,2.773238934) (0.125,2.773238934) (0.1875,2.773238934)
(0.25,2.773238934) (0.3125,2.773238934) (0.375,2.773238934) (0.4375,2.773238934)
(0.5,2.773238934) (0.5625,2.773238934) (0.625,2.773238934) (0.6875,2.773238934)
(0.75,2.773238934) (0.8125,2.773238934) (0.875,2.773238934) (0.9375,2.773238934)
(1,2.773238934) (1.0625,2.773238934) (1.125,2.773238934) (1.1875,2.773238934)
(1.25,2.773238934) (1.3125,2.773238934) (1.375,2.773238934) (1.4375,2.773238934)
(1.5,2.773238934) (1.5625,2.773238934) (1.625,2.773238934) (1.6875,2.773238934)
(1.75,2.773238934) (1.8125,2.773238934) (1.875,2.773238934) (1.9375,2.773238934)
(2,2.773238934) (2.0625,2.773238934) (2.125,2.773238934) (2.1875,2.773238934)
(2.25,2.773238934) (2.3125,2.773238934) (2.375,2.773238934) (2.4375,2.773238934)
(2.5,2.773238934) (2.5625,2.773238934) (2.625,2.773238934) (2.6875,2.773238934)
(2.75,2.773238934) (2.8125,2.773238934) (2.875,2.773238934) (2.9375,2.773238934)
(3,2.773238934) (3.0625,2.773238934) (3.125,2.773238934) (3.1875,2.773238934)
(3.25,2.773238934) (3.3125,2.773238934) (3.375,2.773238934) (3.4375,2.773238934)
(3.5,2.773238934) (3.5625,2.773238934) (3.625,2.773238934) (3.6875,2.773238934)
(3.75,2.773238934) (3.8125,2.773238934) (3.875,2.773238934) (3.9375,2.773238934)
(4,2.773238934) (4.0625,2.773238934) (4.125,2.773238934) (4.1875,2.773238934)
(4.25,2.773238934) (4.3125,2.773238934) (4.375,2.773238934) (4.4375,2.773238934)
(4.5,2.773238934) (4.5625,2.773238934) (4.625,2.773238934) (4.6875,2.773238934)
(4.75,2.773238934) (4.8125,2.773238934) (4.875,2.773238934) (4.9375,2.773238934)
(5,2.773238934)};
\addplot[rust,thick,dashed,no marks] coordinates {
(0,2.773238934) (0.0625,2.774891282) (0.125,2.776499813) (0.1875,2.77806578)
(0.25,2.779590393) (0.3125,2.781074821) (0.375,2.782520199) (0.4375,2.783927622)
(0.5,2.785298152) (0.5625,2.786632818) (0.625,2.787932616) (0.6875,2.78919851)
(0.75,2.790431437) (0.8125,2.791632303) (0.875,2.792801986) (0.9375,2.79394134)
(1,2.79505119) (1.0625,2.79613234) (1.125,2.797185566) (1.1875,2.798211623)
(1.25,2.799211245) (1.3125,2.800185142) (1.375,2.801134005) (1.4375,2.802058504)
(1.5,2.802959289) (1.5625,2.803836994) (1.625,2.804692231) (1.6875,2.805525597)
(1.75,2.806337672) (1.8125,2.807129018) (1.875,2.807900183) (1.9375,2.808651699)
(2,2.809384082) (2.0625,2.810097834) (2.125,2.810793443) (2.1875,2.811471386)
(2.25,2.812132122) (2.3125,2.812776101) (2.375,2.81340376) (2.4375,2.814015523)
(2.5,2.814611803) (2.5625,2.815193001) (2.625,2.815759509) (2.6875,2.816311706)
(2.75,2.816849962) (2.8125,2.817374638) (2.875,2.817886083) (2.9375,2.818384637)
(3,2.818870634) (3.0625,2.819344394) (3.125,2.819806233) (3.1875,2.820256455)
(3.25,2.82069536) (3.3125,2.821123235) (3.375,2.821540364) (3.4375,2.821947021)
(3.5,2.822343473) (3.5625,2.82272998) (3.625,2.823106796) (3.6875,2.823474167)
(3.75,2.823832334) (3.8125,2.824181531) (3.875,2.824521985) (3.9375,2.824853919)
(4,2.825177548) (4.0625,2.825493084) (4.125,2.82580073) (4.1875,2.826100687)
(4.25,2.82639315) (4.3125,2.826678307) (4.375,2.826956344) (4.4375,2.82722744)
(4.5,2.82749177) (4.5625,2.827749505) (4.625,2.828000811) (4.6875,2.82824585)
(4.75,2.82848478) (4.8125,2.828717756) (4.875,2.828944925) (4.9375,2.829166435)
(5,2.829382429)};
\end{axis}
\end{tikzpicture}}
\caption{The nonlinear oscillator with $a=0.5$, $\omega_0=1$, and $\omega_1=0.7$. The two area curves approach the same value. The constant entropy of pure mixing separates it from diffusion. Both panels use the analytic formulas of Example~\ref{ex:closedform}.}
\label{fig:dynamics}
\end{figure}
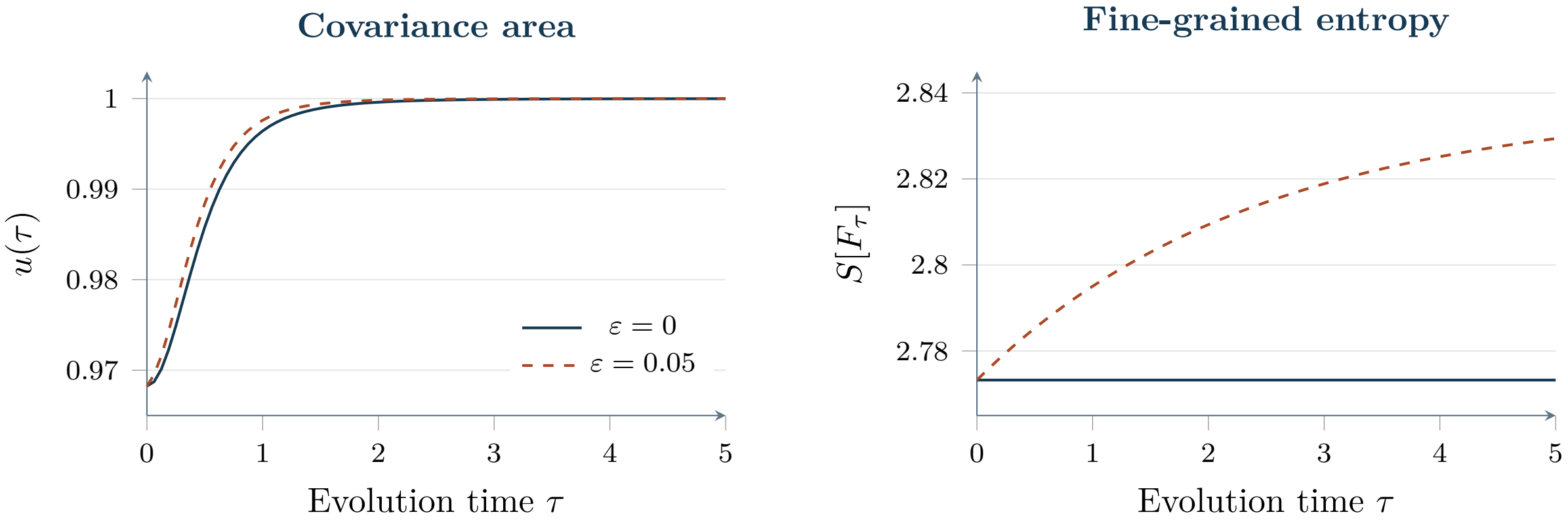

\section{Other observables and fixed symplectic spectra}\label{sec:orbit}

\emph{Compact angles and a Fisher inequality.}
Let $r_c=|\E\ee^{\ii\Theta}|$ and $\theta_0$ be a mean direction when $r_c>0$. Write $b=A^{-1}(r_c)$,
$h_c(r_c)=\log(2\pi I_0(b))-br_c$, and $\Lambda(r_c)=\ee^{h_c(r_c)}$.
At $r_c=0$ take $b=0$ with arbitrary direction. Relative entropy to the von Mises density $\ee^{b\cos(\theta-\theta_0)}/(2\pi I_0(b))$ gives $S[\Theta]\le h_c(r_c)$ with equality exactly for that density \cite{MardiaJupp,Dinov2026}. The identity $h_c'=-b$ shows that $h_c$ is decreasing and strictly concave. In the concentrated limit, $\Lambda\sim\sqrt{2\pi\ee/b}$ by the Bessel asymptotics.

For a joint density of finite entropy on the cylinder with real momentum $p$ of finite variance, subadditivity and Gaussian maximality give
\begin{equation}\label{eq:cylUP}
 \Lambda(r_c)\sigma_p\ge\frac{\ee^{S[\Theta,p]}}{\sqrt{2\pi\ee}},
\end{equation}
with equality exactly for independent von Mises and Gaussian marginals. On the positive half-cylinder let $r_1(J)=|\E(\ee^{\ii\Theta}\mid J)|$ and $\bar r=\E r_1(J)$. The conditional entropy bound and Jensen's inequality give
\[
 \ee^{S[\Theta,J]}\le\ee\,\E J\,\Lambda(\bar r)
 \le\ee\,\E J\,\Lambda(r_c)\le 2\pi\ee\,\E J.
\]
The first inequality uses the entropy maximum of the exponential at fixed positive mean, obtained by relative entropy to that law. Equality requires an exponential action and conditional von Mises laws of constant concentration, and these conditions suffice. For equality also in the second inequality the nonzero conditional first harmonics must share a direction.

For a strictly positive $C^1$ angular density $\phi$ and $r_c>0$, integration by parts gives
$\int\phi'\sin(\theta-\theta_0)\,\dd\theta=-r_c$. Hence
\[
 \Fish[\phi]\E\sin^2(\Theta-\theta_0)\ge r_c^2,\qquad
 \Fish[\phi]=\int\frac{(\phi')^2}{\phi}\,\dd\theta.
\]
Equality in Cauchy--Schwarz requires $\phi'/\phi$ proportional to $\sin(\theta-\theta_0)$, giving exactly the von Mises laws with positive concentration. These first-harmonic statements cannot detect the antipodal concentration in \eqref{eq:extremizer}.

% \emph{Noncanonical observations and multiplicity}.
\begin{proposition}[Entropy of a finite-to-one observation]\label{thm:noncanonical}
Let $X$ have a density of finite entropy on a planar open set and let $Y=T(X)=(u,v)$, where $T$ is $C^1$, $B=\{u,v\}=\det DT\ne0$, and no fiber has more than $w<\infty$ points. Assume $\E|\log|B||<\infty$ and finite second moments of $Y$. Then
\begin{equation}\label{eq:noncanUP}
 \sigma_u\sigma_v\ge\sqrt{\det\Cov Y}\ge
 \frac{\ee^{S[X]}}{2\pi\ee}\exp\{\E\log|B|-H_{\rm sh}\},
 \qquad 0\le H_{\rm sh}\le\log w .
\end{equation}
Here $H_{\rm sh}$ is the conditional discrete entropy of the preimage given $Y$. The determinant bound is sharp for Gaussian output.
\end{proposition}
\begin{proof}
For input density $f$, the area formula gives $g(y)=\sum_{Tx=y} f(x)/|B(x)|$ as the output density. The conditional weight of branch $x$ is $\pi(x)=f(x)/(|B(x)|g(Tx))$ on the input support. Thus $H_{\rm sh}=-\E\log\pi(X)$ and $S[Y]=S[X]+\E\log|B|-H_{\rm sh}$ \cite{GeigerKubin2016}. Apply \eqref{eq:gauss}. The maximal sheet entropy requires $w$ equally likely branches almost surely.
\end{proof}

The local canonical map $(\theta,J)\mapsto(2\theta,J/2)$ followed by \eqref{eq:chart} has unit Jacobian and two sheets. It sends a standard planar Gaussian to a centered Gaussian of covariance $I_2/2$, losing $\log2$ in entropy. Even for an injective map the arithmetic mean of $|B|$ can fail. For $(u,v)=(q,\ee^{aq}p)$, $a\ne0$, pull the standard Gaussian back from $(u,v)$. Then $\E\log|B|=0$, $\E |B|=\ee^{a^2/2}$, and both inequalities in \eqref{eq:noncanUP} are equalities.

\begin{proposition}[Local failure of the arithmetic bound]\label{prop:expectedfails}
For $T\in C^2$ with $B(x_0)\ne0$ and $\nabla B(x_0)\ne0$, every neighborhood of $x_0$ supports a bounded density of finite entropy with
$\sigma_u\sigma_v<\ee^{S[X]}\E |B|/(2\pi\ee)$. The same conclusion holds with $|\E B|$.
\end{proposition}
\begin{proof}
Choose an inverse branch on a closed disk of radius $R$ around $y_0=T(x_0)$ whose preimage lies in the neighborhood. Set $\ell=\log|B|\circ T^{-1}$ there, and pull back $\mathcal N(y_0,\delta^2 I_2)$ conditioned on the disk, assigning zero mass to other branches. The bracket has constant sign on this branch. With $L=R^2/(2\delta^2)$, $Z=1-\ee^{-L}$ and $\epsilon=L\ee^{-L}/Z$, radial integration gives
\[
 \sigma_u\sigma_v=\delta^2(1-\epsilon),\qquad
 \frac{\ee^{S[Y]}}{2\pi\ee}=\delta^2 Z\ee^{-\epsilon}\ge\delta^2 Z(1-\epsilon).
\]
The proposed arithmetic bound would imply $1\ge Z\E\exp(\ell(Y)-\E\ell(Y))$. On the bounded range of the centered exponent, $\ee^x\ge1+x+c x^2$ for some $c>0$. Meanwhile
$\Var\ell(Y)=\delta^2|\nabla\ell(y_0)|^2+o(\delta^2)$. Indeed, writing $Y=y_0+\delta V$ for a standard Gaussian $V$ conditioned on $|V|\le R/\delta$, the difference quotient is bounded by $\|\nabla\ell\|_\infty |V|$ and converges in second moment by dominated convergence. The coefficient is positive by invertibility. The variance term dominates $1-Z$, a contradiction for small $\delta$.
\end{proof}

\emph{Covariance under linear canonical maps}.
Write $\Om=\bigoplus_{j=1}^n\Om_1$, $\Om_1=\begin{psmallmatrix}0&1\\-1&0\end{psmallmatrix}$. Williamson's theorem \cite{Williamson1936} gives $\Sigma=S\diag(\nu_1,\nu_1,\ldots,\nu_n,\nu_n)S^\top$ with $S\Om S^\top=\Om$ and $0<\nu_1\le\cdots\le\nu_n$. We use increasing order throughout. The eigenvalues of $\Om\Sigma$ are $\pm\ii\nu_j$. The aggregate bound is a consequence of the block determinant inequality \cite{HornJohnson}, Williamson's theorem, and \eqref{eq:gauss}. It takes the form
\begin{equation}\label{eq:aggregate}
 \prod_j u_j\ge\sqrt{\det\Sigma}=\prod_j\nu_j\ge
 \frac{\ee^{S[F]}}{(2\pi\ee)^n}.
\end{equation}
Equality on the left requires vanishing cross-mode covariance blocks, and equality on the right requires a Gaussian. Each condition is also sufficient on its respective side.

\begin{proposition}[Individual areas]\label{thm:perdof}
Each $u_j\ge\nu_1$. Equality holds precisely when mode $j$ is uncorrelated with the others and the symplectic eigenvalue of its isolated block is the smallest one. In particular, when all $\nu_j=\nu$, every uncorrelated mode attains $\nu$.
\end{proposition}
\begin{proof}
Williamson congruence gives $\Sigma+\ii\nu_1\Om\succeq0$. Its $j$th principal block has determinant $u_j^2-\nu_1^2\ge0$. At equality extend a nonzero null vector of that block by zeros. Its quadratic form vanishes, so it is a null vector of the full positive semidefinite matrix. Its real and imaginary parts in the original block span $\R^2$, since otherwise that block would have a real null vector despite $\Sigma_{jj}\succ0$. Every cross block in the corresponding column annihilates both parts and vanishes. The converse follows by direct sum.
\end{proof}

For clarity and consistency, we record the full characterization due to Eisert, Tyc, Rudolph, and Sanders \cite{EisertTycRudolphSanders2008,IvanSimon2008}. A sorted positive vector $c_1\le\cdots\le c_n$ is the sorted list of $u_j$ on this orbit precisely when
\begin{equation}\label{eq:ETRS}
 \sum_{i=1}^k c_i\ge\sum_{i=1}^k\nu_i\quad(1\le k\le n),
 \qquad c_n-\sum_{i<n}c_i\le\nu_n-\sum_{i<n}\nu_i .
\end{equation}
Both sides scale linearly with the covariance, so a choice of quantum vacuum normalization places no restriction on this classical application. For two modes the conditions become $u_1+u_2\ge\nu_1+\nu_2$ and $|u_1-u_2|\le\nu_2-\nu_1$. For equal symplectic eigenvalues the excesses $e_j=u_j-\nu$ are nonnegative and obey $e_j\le\sum_{k\ne j}e_k$.

Therefore, on the equal-spectrum orbit an uncorrelated covariance minimizes all the areas. For a Gaussian on this orbit $S_j=\log(2\pi\ee u_j)\ge S[F]/n$, with equality precisely for a mode independent of the rest. The uniqueness claim in \cite[Conjecture~3.22(iii)]{Dinov2026} fails at a fixed action law. Both states in Proposition~\ref{prop:counterexample} attain their own common spectral floor, and a fourth-harmonic perturbation can even preserve the entire covariance $I_4$. For unequal action means the uniform state itself need not attain the smallest eigenvalue in every block.

With total entropy alone, even a Gaussian can have arbitrarily small $u_1$. For two modes take covariance $\diag(b,b,b^{-1},b^{-1})$ and let $b\downarrow0$. The determinant stays equal to one while the spectrum changes.

The quadratic invariant
\begin{equation}\label{eq:seralian}
 \Delta(\Sigma)=-\tfrac12\tr((\Om\Sigma)^2)
   =\sum_{j,k}\det\Sigma_{jk}=\sum_j\nu_j^2
\end{equation}
follows by applying $\tr(\Om_1X\Om_1X^\top)=-2\det X$ to each block \cite{SerafiniIlluminatiDeSiena2004}. Nonlinear Hamiltonian maps can change the spectrum. For example the time-one flow of $H=-b(q^3/3-q)$ sends $(q,p)$ to $(q,p+b(q^2-1))$. A standard Gaussian is taken to a law of unchanged entropy with covariance $\diag(1,1+2b^2)$. Thus, \eqref{eq:ETRS} at a later time uses the instantaneous spectrum whenever the moments exist.

\section{Entropy, volume, and canonical structure}\label{sec:invariance}

Changing coordinates and transporting the reference measure together leaves relative densities unchanged. A different question concerns an active diffeomorphism $f$ on a fixed smooth reference space $(X,\mu)$. For its positive volume Jacobian $J_f$, change of variables gives
\begin{equation}\label{eq:entshift}
 S_\mu[f_*F]=S_\mu[F]+\E_F\log J_f
\end{equation}
when $S_\mu[F]$ is finite and $\E_F|\log J_f|<\infty$. Entropy is invariant for every compactly supported continuous density exactly when $J_f=1$. To see necessity, localize the test densities around each point and use continuity. For a bounded $\log J_f$ on the punctured plane, testing only $r(J)U_1$ for all finite-entropy $r$ is equivalent to $\int\log J_f(\theta,J)\,\dd\theta=0$ for every $J$. This follows by localizing $r$ in the action variable. Such tests alone do not determine the volume. On the punctured plane the diffeomorphism $(\theta,J)\mapsto(\theta,J\ee^{b\cos\theta})$ has $\log J_f=b\cos\theta$ with zero average on every circle, for arbitrary $b$.

No nonzero locally finite Borel measure on $\R^m$, $m\ge1$, is invariant under all diffeomorphisms. Translation invariance forces a multiple of Lebesgue measure and dilation by two forces that multiple to vanish. Additional variables can compensate for the base Jacobian, in several ways.

\begin{proposition}[First-order linear lifts]\label{thm:natural}
Let $\varrho\colon\GL(m,\R)\to\GL(V)$ be a smooth representation on a finite-dimensional real vector space. The lifted transformations
\[
 (q,v)\longmapsto (f(q),\varrho(Df(q))v)
\]
for all smooth diffeomorphisms of $\R^m$ admit an invariant measure with continuous, everywhere positive density exactly when
$|\det\varrho(A)|=|\det A|^{-1}$ for every $A$. In this case Lebesgue measure on the product is invariant.
\end{proposition}
\begin{proof}
The derivative is block triangular with diagonal blocks $Df$ and $\varrho(Df)$. Their determinants give sufficiency. Necessity follows at the fixed point $(0,0)$ of the lift of $f(q)=Aq$, where the positive density cancels.
\end{proof}

The cotangent representation $A^{-\top}$ satisfies the criterion. So do a single scalar transforming by $|\det A|^{-1}$ in any base dimension and, for $m=1$, the two-dimensional representation $|A|^{-1/2}I_2$. Even the dimension of the compensating space is therefore undetermined by entropy invariance.

For one base variable and one scalar fiber, continuity and multiplicativity leave exactly $p\mapsto p/f'(q)$ and $p\mapsto p/|f'(q)|$. Indeed, the absolute character is fixed by the determinant and the sign character is trivial on positive numbers. Both preserve unsigned area. Only the first preserves $\dd q\wedge\dd p$ under orientation-reversing base changes. If the configuration space splits into independently relabeled one-variable factors, each with a single compensating coordinate, the same classification applies factor by factor. This is a structural assumption on the transformations, independent of statistical dependence in a state.

The cotangent lift preserves $\sum p_j\,\dd q_j$ and hence $\omega$ for arbitrary base diffeomorphisms. Its invariant continuous positive density is unique up to scale \cite{Dinov2026}. In fact translations make the density independent of $q$, and positive base dilations scale $p$ toward zero, so continuity forces its value everywhere to equal its value at zero. Choosing canonical pairs is compatible with the complex coordinates in \eqref{eq:chart}. Volume invariance alone does not specify a complex structure.

\emph{The symplectic or antisymplectic alternative}.
The smallest symplectic eigenvalue determines the linear symplectic capacity of the unit covariance ellipsoid up to a factor of $\pi$. 
In the spectral characterization Theorem \ref{thm:spectral}, the equivalence of (a) and (d) is the criterion of Hofer and Zehnder for linear maps preserving the symplectic capacities of all ellipsoids \cite{HZ94,Dias}. Theorem \ref{thm:spectral} provides a direct proof only using second moments.
%%%%% OLD
% The associated sign ambiguity also occurs in results on ellipsoid capacities and covariance of the Wigner transform \cite{Dias},
% and spectral charecterization Theorem \ref{thm:spectral} provides a direct test only using the second moments.

\begin{theorem}[Spectral characterization up to sign]\label{thm:spectral}
For $T\in\GL(2n,\R)$ the following conditions are equivalent.
\begin{enumerate}[label=(\alph*)]
\item $T^\top\Om T=\Om$ or $T^\top\Om T=-\Om$.
\item $T\Sigma T^\top$ and $\Sigma$ have the same symplectic spectrum for every $\Sigma\succ0$.
\item $\Delta(T\Sigma T^\top)=\Delta(\Sigma)$ on some nonempty open set of positive definite matrices.
\item $\nu_1(T\Sigma T^\top)=\nu_1(\Sigma)$ for every $\Sigma\succ0$.
\end{enumerate}
Preservation of every labeled $u_j$ for all positive definite $\Sigma$ is equivalent to $T=\bigoplus_j T_j$ with $|\det T_j|=1$ independently for each $j$.
\end{theorem}
\begin{proof}
Under (a), $\Om T\Sigma T^\top$ is similar to $\pm\Om\Sigma$, giving (b), which implies (c) and (d). For (c) put $B=T^\top\Om T$. By \eqref{eq:seralian}, $\tr((B\Sigma)^2)=\tr((\Om\Sigma)^2)$ is a polynomial identity, hence valid on every symmetric matrix. At $\Sigma=xx^\top+yy^\top$ it gives $(x^\top B y)^2=(x^\top\Om y)^2$. Factoring this identity in the polynomial ring in $x,y$ gives one common sign $B=\pm\Om$.

For (d), $\nu_1^{-1}$ is the spectral radius of $\Sigma^{-1}\Om$. Hence $P\Om$ and $P T^{-1}\Om T^{-\top}$ have equal spectral radii for all $P\succ0$ and by continuity for $P\succeq0$. For $P=xx^\top+yy^\top$ and a skew matrix $A$, the radius of $PA$ is $|x^\top A y|$, by interchanging the two rectangular factors $[x\ y]$ and $[x\ y]^\top A$. The same polynomial argument gives $T^{-1}\Om T^{-\top}=\pm\Om$, equivalent to (a).

Finally, for the same rank-two test matrix, $\det P_{jj}=[(\dd q_j\wedge\dd p_j)(x,y)]^2$, where the square is taken after evaluation. Preservation by continuity gives preservation of each two-form up to its own sign. Its kernel is invariant, and intersecting the kernels of all other forms shows that each coordinate plane is invariant. The determinant condition and the converse follow on each plane.
\end{proof}

For a $C^1$ diffeomorphism and compactly supported $Z$ of positive definite covariance $\Sigma$, uniform first-order expansion gives
\[
 \epsilon^{-2}\Cov\!\big(f(z_0+\epsilon Z)\big)\to Df(z_0)\Sigma Df(z_0)^\top .
\]
Every positive definite covariance can be realized by a linear image of a suitably normalized uniform ball. Thus preservation in the limit of $\epsilon^{-2}\nu_1$ or $\epsilon^{-4}\Delta$ of these output covariances for every probe forces $f^*\omega=\pm\omega$. The sign is constant on a connected domain. The reflection $\diag(1,-1,\ldots,1,-1)$ reverses $\omega$ and preserves all the spectral statistics. Its determinant is $(-1)^n$, so ordinary orientation cannot select the sign for even $n$. A signed bracket measurement or the requirement $f^*\omega=\omega$ does select it.

\section{Directional entropy and a relativistic spin orbit}\label{sec:directional}

\emph{The finite cylinder.}
A classical spin of length $s>0$ takes values on $\Stwo_s$. In this section, $s$ denotes spin length,
and with polar angle $\vartheta$ and azimuth $\varphi$, the symplectic form is
\[
 \omega_s=s\sin\vartheta\,\dd\vartheta\wedge\dd\varphi
         =\dd\varphi\wedge\dd S_z,\qquad S_z=s\cos\vartheta .
\]
The chart excludes the poles, a null set for the Liouville measure $\mu_s=s\,\dd^2\Omega$ of mass $A_s=4\pi s$. In particular $\{\varphi,S_z\}=1$, and substituting $S_x+\ii S_y=\sqrt{s^2-S_z^2}\,\ee^{\ii\varphi}$ gives $\{S_i,S_j\}=\epsilon_{ijk}S_k$. This finite cylinder has bounded conjugate coordinate. A translation $J=S_z+s$ places it in the chart \eqref{eq:chart}. The construction is classical for every $s>0$. The integrality of $2s/\hbar$ is a separate prequantization condition, obtained by integrating $\omega_s/(2\pi\hbar)$ over the sphere \cite{Woodhouse}.

For a finite-entropy density $f$ let $r_c=|\E\ee^{\ii\varphi}|$. By the angular argument for \eqref{eq:cylUP} and subadditivity,
\[
 \ee^{S[f]}\le\Lambda(r_c)\ee^{S[S_z]}\le4\pi s .
\]
Equality in the first inequality holds exactly for an independent height and von Mises azimuth. Changing the reference axis changes $r_c$. A rotation-invariant bound uses the polarization $R=|\E\mathbf S|/s$.

\begin{proposition}[Polarization at prescribed entropy]\label{thm:langevin}
Let $L(b)=\coth b-1/b$ for $b>0$, with $L(0)=0$. For $0\le R<1$ and $b=L^{-1}(R)$,
\begin{equation}\label{eq:langevin}
 S[f]\le\log A_s+h_L(R),\qquad h_L(R)=\log\frac{\sinh b}{b}-bR .
\end{equation}
Equality holds exactly for the Fisher density $f_b(\mathbf S)=b\exp(b\mathbf e\cdot\mathbf S/s)/(A_s\sinh b)$ with $\mathbf e$ along the mean, interpreted as the uniform law when $R=0$. The continuous convention is $h_L(0)=0$.
\end{proposition}
\begin{proof}
Integrating the exponential over the sphere gives $A_s\sinh b/b$. Its log derivative is $L(b)$ and its second log derivative is a strictly positive variance, so $L$ increases from zero to one. The bound is $\KL(f\|f_b)\ge0$, and $h_L'(R)=-b$. These formulas also follow from the classical magnetic dipole ensemble in a uniform field \cite{Fisher1953,MardiaJupp}.
\end{proof}

Hamiltonian evolution on the sphere conserves $S[f]$ and therefore bounds $R$ by $h_L^{-1}(S[f]-\log A_s)$. For the twist Hamiltonian $\chi S_z^2/2$ with $\chi\ne0$, $\varphi$ advances by $\chi S_z\tau$. The transverse mean tends to zero by the Riemann--Lebesgue lemma, while $\E S_z$ stays fixed. For a nonuniform Fisher density initially polarized in the transverse plane, the twisted density at any $\tau\ne0$ has a height-dependent azimuthal direction and cannot be a Fisher density. The bound then becomes strict.

The same chart illustrates Proposition~\ref{prop:expectedfails}. On the upper hemisphere the absolute Jacobian for $(S_x,S_y)$ is $S_z=\sqrt{s^2-S_x^2-S_y^2}$. For a centered isotropic Gaussian output of scale $\sigma$ truncated to the disk of radius $s$, the ratio $\sigma_{S_x}\sigma_{S_y}/[\ee^{S[f]}\E S_z/(2\pi\ee)]$ is approximately $0.999946$, $0.998847$, and $0.993745$ at $\sigma/s=0.1,0.2,0.3$, respectively. These one-dimensional quadratures illustrate the failure of the arithmetic bound. The local proof makes no numerical assumption.

\emph{Canonical spin and its moment map}.
Use units with light speed one, signature $(+,-,-,-)$, and $\epsilon_{0123}=+1$. For positive mass $m$ and spin $s$ the positive-energy Poincar\'e orbit has a canonical realization on $T^*\R^3\times\Stwo_s$ \cite{Souriau,Andrzejewski2020,Pryce1948,NewtonWigner1949,Foldy1956}. Denote its coordinates by $(\mathbf q,\mathbf p,\mathbf s)$, with the orbital and spin brackets commuting. At coordinate time zero let $E=\sqrt{m^2+|\mathbf p|^2}$ and
\begin{equation}\label{eq:generators}
 H=E,\quad \mathbf P=\mathbf p,\quad \mathbf J=\mathbf q\times\mathbf p+\mathbf s,\quad
 \mathbf K=E\mathbf q+\frac{\mathbf p\times\mathbf s}{E+m}.
\end{equation}
The sign convention gives $\{K_i,P_j\}=\delta_{ij}E$ and $\{K_i,H\}=p_i$. The rotation brackets follow by the vector transformation law. For the boost bracket put $\mathbf A=\mathbf p\times\mathbf s/(E+m)$. The orbital part of $\{E q_i,E q_j\}$ is $-\epsilon_{ijk}(\mathbf q\times\mathbf p)_k$. The remaining terms are the components of the antisymmetric matrix dual to
\[
 E\nabla_{\mathbf p}\times\mathbf A+
 \frac{\mathbf p(\mathbf p\cdot\mathbf s)}{(E+m)^2}
 =\left(-\frac{2E}{E+m}+\frac{|\mathbf p|^2}{(E+m)^2}\right)\mathbf s
 =-\mathbf s,
\]
where $\{A_i,A_j\}_{\rm spin}=\epsilon_{ijk}p_k(\mathbf p\cdot\mathbf s)/(E+m)^2$ follows from the sphere bracket. Thus $\{K_i,K_j\}=-\epsilon_{ijk}J_k$.

The Pauli--Luba\'nski vector $W=(\mathbf P\cdot\mathbf J,H\mathbf J+\mathbf P\times\mathbf K)$ is
\begin{equation}\label{eq:PL}
 W^0=\mathbf p\cdot\mathbf s,\qquad
 \mathbf W=m\mathbf s+\frac{(\mathbf p\cdot\mathbf s)\mathbf p}{E+m}.
\end{equation}
Equivalently $W=\mathsf L(\mathbf p)(0,m\mathbf s)$ for the rotation-free boost taking $(m,\mathbf0)$ to $P=(E,\mathbf p)$. Hence, $P^2=m^2$, $W^2=-m^2s^2$ and $P\cdot W=0$. Conversely these orbit data and $\mathbf K$ give $\mathbf s=(\mathbf W-W^0\mathbf p/(E+m))/m$ and $\mathbf q=(\mathbf K-\mathbf A)/E$, and a substitution recovers $\mathbf J$. This smooth inverse and the brackets above identify the symplectic orbit, including its Liouville measure $\dd^3q\,\dd^3p\,\dd\mu_s$. The two null vectors $P/m\pm W/(ms)$ are future directed, have mutual product two, and recover $P,W$ by sum and difference \cite{Dinov2026}. They do not encode the position.

Let $n_{(i)}=\mathsf L(\mathbf p)(0,\mathbf e_i)$ be the spatial vectors of the canonical tetrad. The spin tensor is specified by $S_{\mu\nu}P^\nu=0$ and the rest-frame values $S_{ij}=\epsilon_{ijk}s_k$. In the stated convention,
\[
 W_\mu=\tfrac12\epsilon_{\mu\nu\rho\sigma}S^{\nu\rho}P^\sigma,\qquad
 S^{\mu\nu}=-m^{-2}\epsilon^{\mu\nu\rho\sigma}W_\rho P_\sigma .
\]
Both identities hold in the rest frame and are tensorial. In particular they require the momentum. The spatial components $S_{ij}=\epsilon_{ijk}\Sigma_k$ have
$\boldsymbol\Sigma=E\mathbf s/m-(\mathbf p\cdot\mathbf s)\mathbf p/[m(E+m)]$, and $S_{0i}=(\mathbf p\times\mathbf s)_i/m$.

\begin{theorem}[Conjugacy for the canonical spin phase]\label{thm:conjugate}
The zero-average moment map for the rotation of $\mathbf s$ about $\mathbf e_3$ at fixed $(\mathbf q,\mathbf p)$ is
\begin{equation}\label{eq:conjugate}
 s_3=-W\cdot n_{(3)}/m=S_{\mu\nu}n_{(1)}^\mu n_{(2)}^\nu.
\end{equation}
A fixed linear component of $W$ or a fixed linear functional of the spin tensor has bracket one with the canonical azimuth on the entire nonpolar spin chart only for a closed momentum set with empty interior.
\end{theorem}
\begin{proof}
The sphere bracket gives $\{\varphi,s_3\}=1$. The Hamiltonian vector field rotates the spin and fixes the orbital coordinates. Any two moment maps for this action differ by a constant on the connected orbit. The zero spherical average selects $s_3$. A variable satisfying just the bracket identity has greater freedom, since an arbitrary function of $(\mathbf q,\mathbf p,\varphi)$ may be added locally. Evaluate both contractions in the rest tetrad to obtain \eqref{eq:conjugate}.

Write a component as $\mathbf c(\mathbf p)\cdot\mathbf s$. Its bracket is
\[
 \{\varphi,\mathbf c\cdot\mathbf s\}
 =c_3-\frac{s_3(c_1s_1+c_2s_2)}{s_1^2+s_2^2}.
\]
It equals one identically in spin exactly when $\mathbf c=\mathbf e_3$. For $-W\cdot a/m$ and $\mathbf b\cdot\boldsymbol\Sigma+\sum_i d_i S_{0i}$ the respective coefficients are
\begin{align*}
 \mathbf c_a&=\mathbf a-\frac{\mathbf p}{m}\left(a^0-\frac{\mathbf p\cdot\mathbf a}{E+m}\right),\\
 \mathbf c_{b,d}&=\frac{E}{m}\mathbf b-\frac{(\mathbf p\cdot\mathbf b)\mathbf p}{m(E+m)}
                     +\frac{\mathbf d\times\mathbf p}{m}.
\end{align*}
These are real analytic in momentum. Equality on an open set implies equality everywhere. Evaluation at zero requires $\mathbf a=\mathbf e_3$ or $\mathbf b=\mathbf e_3$, respectively. The odd part in momentum would force $a^0=0$ or $\mathbf d=0$. The even part then fails for nonzero momenta parallel to $\mathbf e_3$ in the vector case and perpendicular to it in the tensor case. The equality sets are closed by continuity. In particular, $W^3/m$ qualifies on the plane $p_3=0$ and $\Sigma_3$ on the axis $p_1=p_2=0$, with no other momenta in either case.
\end{proof}

The contractions in \eqref{eq:conjugate} are unchanged under simultaneous transport of their arguments. An observer constructing a fresh canonical tetrad at the transformed momentum generally uses different axes. This distinction controls the transformation of the directional marginal.

% \emph{Frame dependence and the equality case}
\begin{theorem}[Entropy on the massive spinning orbit]\label{thm:orbitUP}
Let $F$ be a probability density of finite total entropy on $T^*\R^3\times\Stwo_s$. Write $f$ for its canonical spin marginal and $R=|\E\mathbf s|/s$.
\begin{enumerate}[label=(\alph*)]
\item Total entropy is invariant under the proper orthochronous Poincar\'e action and under Hamiltonian evolution on the orbit.
\item In every inertial frame with finite orbital second moments,
\begin{equation}\label{eq:orbitUP}
 \ee^{S[F]}\le (2\pi\ee)^3u_1u_2u_3\, A_s\,\ee^{h_L(R)} .
\end{equation}
Equality holds precisely for a product of a Gaussian orbital law without cross-mode covariances and a Fisher spin law in that frame.
\item For a proper orthochronous Lorentz transformation $\Lambda$ the canonical spin becomes $\mathbf s'=R_W(\Lambda,\mathbf p)\mathbf s$, where $R_W$ is the spatial rotation in
\[
 \mathsf L(\mathbf p')^{-1}\Lambda\mathsf L(\mathbf p)
       =\diag(1,R_W),\qquad P'=\Lambda P .
\]
If spin and momentum are independent in the initial frame, the transformed spin density $g$ satisfies $R'\le R$ and $S[g]\ge S[f]$ in the extended real sense. If $S[f]>-\infty$, both marginal entropies are finite and, with $\nu$ the law of $R_W$ and $f_Q(x)=f(Q^{-1}x)$,
\begin{equation}\label{eq:mixkl}
 S[g]-S[f]=\int\KL(f_Q\|g)\,\dd\nu(Q).
\end{equation}
Equality then holds exactly when $f_Q=g$ almost everywhere for $\nu$-almost every $Q$.
\end{enumerate}
\end{theorem}

\begin{proof}
The coadjoint action and Hamiltonian flow preserve the symplectic form and its volume. For part (b), let $\Gamma$ be any nondegenerate orbital Gaussian and $U=\mu_s/A_s$. Finite total entropy and the orbital moment assumption give
\[
 \KL(F\|\Gamma\otimes U)=-S[F]-\E_F\log\Gamma+\log A_s<\infty ,
\]
where $\Gamma$ inside the logarithm denotes its density. Projection gives $\KL(f\mu_s\|U)<\infty$ and finite orbital relative entropy to $\Gamma$, so both marginal differential entropies are finite. Subadditivity, \eqref{eq:aggregate}, and \eqref{eq:langevin} prove (b) with the stated equality conditions.

For part (c), $W$ transforms as a four-vector. Applying \eqref{eq:PL} in each frame gives the rotation formula because the indicated Lorentz product fixes the timelike rest vector. Independence gives $g=\int f_Q\,\dd\nu(Q)$ and $\E\mathbf s'=(\E R_W)\E\mathbf s$. The triangle inequality gives the polarization contraction. The chain rule on rotations and spin, relative to $\nu\otimes U$ with $U=\mu_s/A_s$, gives
\[
 \log A_s-S[f]=\KL(g\mu_s\|U)+\int\KL(f_Q\|g)\,\dd\nu(Q).
\]
All terms are nonnegative, possibly infinite. When the left side is finite subtraction is legitimate, yielding \eqref{eq:mixkl} and its equality criterion. If $S[f]=-\infty$ the inequality is automatic.
\end{proof}

A Lorentz transformation preserves the full phase volume. A spin measurement that discards momentum averages over momentum-dependent rotations. For finite spin entropy the increase in \eqref{eq:mixkl} is the mutual information between the transformed spin and the random rotation. An initially correlated spin and momentum need not obey this contraction. The change of the reduced spin law has a quantum counterpart \cite{PeresScudoTerno2002}, although the entropy here is classical.

\begin{example}[A finite total entropy with two divergent marginal entropies]\label{ex:infinite}
We show why the qualification in Theorem \ref{thm:orbitUP} part (c) is essential. Take a rotation-free boost of nonzero rapidity $\eta$ along $\mathbf e_1$. The Wigner rotation $Q(\mathbf p)$ is smooth near zero, with $Q(0)=I$. Choose $L\ge1$ and $r_0>0$ so that $\|Q(\mathbf p)-I\|\le L|\mathbf p|$ on $|\mathbf p|<r_0$. For $0<r_*<\min(1/4,Lr_0)$ set $r_n=r_*\exp(-16^n)$ for $n\ge1$. Define a spin cap and momentum ball by
\[
 C_n=\{x\mid |x/s-\mathbf e_3|<r_n\},\qquad
 B_n=\{\mathbf p\mid |\mathbf p|<r_n/L\}.
\]
Let the independent spin and momentum densities be
\[
 f=\sum_{n\ge1}2^{-n}\frac{\mathbf1_{C_n}}{\mu_s(C_n)},\qquad
 h=\sum_{n\ge1}2^{-n}\frac{\mathbf1_{B_n}}{|B_n|}.
\]
These densities are finite almost everywhere. A cap of chordal radius $r$ on the unit sphere has probability $r^2/4$ under $U$. Let $D_n$ have the same center and twice the radius of $C_n$. The two $n$th mixture components together have probability $4^{-n}$ and are sent into $D_n$. For any probability $P$, binary coarse graining gives $\KL(P\|U)\ge P(D_n)\log(1/U(D_n))-\log2$. Therefore
\[
 \KL(g\mu_s\|U)\ge 4^{-n}(2\cdot16^n-2\log r_*)-\log2\longrightarrow\infty.
\]
The analogous argument with $C_n$ and mass $2^{-n}$ gives $S[f]=S[g]=-\infty$.

The rotated laws are distinct. The only point near which $f$ is essentially unbounded in every neighborhood is $s\mathbf e_3$. Its image is $sQ(\mathbf p)\mathbf e_3$. Use the boost convention $P^{\prime\,1}=P^1\cosh\eta+P^0\sinh\eta$. For $\mathbf p=t\mathbf e_3$, boosting \eqref{eq:PL} and using $\mathbf s'=(\mathbf W'-W'^0\mathbf p'/(E'+m))/m$ gives
\[
 \big(Q(t\mathbf e_3)\mathbf e_3\big)_1
   =\frac{t\sinh\eta}{m+\sqrt{m^2+t^2}\cosh\eta}.
\]
Opposite small nonzero values of $t$ give separated directions. By continuity, two neighborhoods of positive $h$-mass retain that separation.

Finally, set $V(\mathbf p,x)=h(\mathbf p)f(x)$. Where $0<V<\infty$, let $F(\mathbf q,\mathbf p,x)$ be the indicator of the centered position cube of side $V^{1/3}$, and zero elsewhere. The position integral is $V$, so $F$ has unit mass, independent spin and momentum, and $S[F]=0$. Its position second moment is infinite. The integral of $|\mathbf q|^2$ over the cube is $V^{5/3}/4$, and $\int f^{5/3}\dd\mu_s\ge2^{-5n/3}\mu_s(C_n)^{-2/3}\to\infty$. This example lies outside part (b), just as the projection argument there requires.
\end{example}

For a momentum distribution axially symmetric about the boost direction $\mathbf e$, Rodrigues' formula gives

\begin{equation}\label{eq:depol}
 \E R_W=c\,\mathbf e\mathbf e^\top+
 \tfrac12(1+c)(I-\mathbf e\mathbf e^\top),\qquad c=\E\cos\Omega_W .
\end{equation}
Indeed, the rotation axis is normal to the boost-momentum plane when the boosts are noncollinear.
%%%% Clarification
% The azimuthal averaging needs the momentum distribution to be axially symmetric about the boost direction e itself. Symmetry about another axis is not enough. For a narrow isotropic Gaussian centered at a small nonzero multiple of e₃, which is symmetric about e₃, and a boost along e₁, the formula for Q(te₃)e₃ in Example 10.4 gives a nonzero first component, while (10.7) gives zero. 
At fixed longitudinal momentum and transverse radius its azimuthal mean is zero and its mean outer product is $(I-\mathbf e\mathbf e^\top)/2$. For an isotropic Gaussian momentum with component standard deviation $\sigma_p=m$ and boost rapidity $2$, numerical quadrature gives $c\simeq0.784374$ and transverse factor $0.892187$. This is a frame-dependent prediction for a specified ensemble and spin convention. The invariant quantity in Theorem~\ref{thm:orbitUP} is the total entropy.

\section{Discussion}\label{sec:conclusions}
The distinction between action and covariance constraints resolves the apparent conflict between two uses of equipartition. Fixing the law of each radius allows a redistribution of angular probability. The resulting anisotropy lowers an area even at zero mean. Fixing the symplectic spectrum instead restricts the changes of area to those compatible with a linear canonical transformation. A uniform phase maximizes area in the first problem, while a decorrelated covariance with equal symplectic eigenvalues minimizes each area on its orbit.

When the mean is free, its direction relative to the covariance axes matters. For small deficits the Gaussian comparison detects an obstruction in the fourth radial coefficient. For large deficits the remaining degree of freedom is a conditional probability of a sign. These conclusions concern the optimum value. Uniqueness up to orthogonal transformations at finite positive deficit and the possible changes in the orientation of the minimizing mean remain open here. For general action distributions the four-moment reduction still applies, but neither the saddle argument nor the two asymptotic constants follows from finiteness of the mean.

A direct oscillator experiment would record both scaled quadratures in each repetition. A preparation with the same energy distribution and different angular distributions can test the conditional dynamics in \eqref{eq:transport}. When both harmonics are present initially, comparing them at fixed action distinguishes the damping rates $\varepsilon$ and $4\varepsilon$ from frequency dispersion across actions. An observed decay of the unconditional second harmonic alone cannot distinguish them. The algebraic inequalities by themselves cannot validate the latent-phase interpretation. Such a test requires a calibrated observation law and a prediction for the preparation or evolution.

\newpage

\section*{Acknowledgments and declarations}

\noindent\textit{Acknowledgments.} The work of Gabriele Carcassi and Christine Aidala motivated these questions. The authors thank the SOCR space-kime group for productive discussions. 
% The spin-entropy example and the angular likelihood estimate draw on H. Ma and W. Zhang, \emph{Entropy hypotheses and covariance bounds} (December 8, 2026, \href{https://creativecommons.org/licenses/by/4.0/}{CC BY 4.0}).

\vskip 15 pt

\smallskip\noindent\textit{Data and computation.} This study uses no external observations. The accompanying computational supplement ($\text{V4\_Entropy\_and\_Covariance\_Verification\_Supplement.zip}$) provides the three notebooks, executable verification programs, interval endpoints, and numerical trial parameters. The analytic proofs of the extremal formulas do not depend on simulations. The Lean declaration in \cite{Lean2026} concerns the specific $a=1/2$ refutation in Proposition~\ref{prop:counterexample}. It was not independently rebuilt for this study.
\vskip 15 pt

\smallskip\noindent\textit{Use of AI tools.} Haobo Ma and Wenlin Zhang provide the following disclosure. In preparing this manuscript, the authors used AI tools (ChatGPT Pro, Codex and Claude) for literature search, computation, checking and formal verification in Lean. All proofs can be checked by hand, and the computations can be reproduced from the accompanying verification package. The authors take full responsibility for the content. 
Ivo Dinov used AI tools for notebook debugging, documentation, and \LaTeX{} formatting. 

\newpage

\appendix
APPENDIX

\section{Numerical enclosures and reproducibility}\label{sec:cert}
\subsection{The centered envelope}
For $\ell(x)=\log I_0(x)$ let $B=\E\ell(\lambda J)$ and $Q=\E[J\ell(\lambda J)]$ under the unit exponential law. Integration by parts gives $\lambda m=Q-B$ and $c=Q-2B$. The grid calculation for $\lambda=k/20$, $0\le k\le40$, uses the positive series for $I_0$. After term $N$, the first omitted term divided by $1-x^2/[4(N+2)^2]$ bounds the remainder whenever the denominator is positive. The stopping tolerance is $10^{-42}$ relative to the lower partial sum.

The derivatives of $\ell$ are cumulants of $\cos\Theta$ under exponential tilting. The absolute bounds for orders one through four are $1,1,2,4$, respectively. For the last two, write $Y=\cos\Theta-\E\cos\Theta$ and use $|Y|\le2$, $\E Y^2\le1$, and $\ell^{(4)}=\E Y^4-3(\E Y^2)^2$. On $[a,a+1]$ put $b=a+1$,
\[
 P_4=\lambda b+4\lambda+6\lambda^2+8\lambda^3+4\lambda^4,\qquad
 P_3=\lambda b+3\lambda+3\lambda^2+2\lambda^3 .
\]
Fourth derivatives of the two integrands including $\ee^{-J}$ are bounded in absolute value by $\ee^{-a}P_4$ and $\ee^{-a}(bP_4+4P_3)$. Composite Simpson error on a unit interval is at most that bound divided by $180N^4$ for even $N$ subdivisions. Powers of two are chosen so each error is at most $10^{-10}/40$. At $T=40$ the two positive tails are bounded by $\lambda(T+1)\ee^{-T}$ and $\lambda(T^2+2T+2)\ee^{-T}$. The program uses directed 50-digit decimal arithmetic and widens correctly rounded elementary functions by a neighboring representable value \cite{PythonDecimal}.

For an independent enclosure, integrate $\ee^{-J}A(\lambda J)$ and $J\ee^{-J}A(\lambda J)$, whose integrals are $b(\lambda)/\lambda$ and $m(\lambda)$ for $\lambda>0$. The first identity follows by integration by parts. The zero multiplier is evaluated exactly. The supplement uses both 64-bit adaptive ball integration on $[0,50]$ with error targets $2^{-50}$ and corresponding exponential tail bounds, and a 160-bit Gauss--Legendre calculation \cite{Johansson2017,Johansson2018}. For the latter, begin with $[0,h_0]$, where $h_0=1/2$ on the grid and $h_0=1/256$ at the two root endpoints in \eqref{eq:floor-zero}. Bisect each successive $[a,2a]$, starting at $a=h_0$, until $T=64$. The tails are bounded by $\ee^{-T}$ and $(T+1)\ee^{-T}$.

Here is an explicit error estimate for the 30-node rule. In a complex disk of radius equal to the panel length about any point of the first panel, $|\im(\lambda z)|\le1$. The integral representations give $|I_0(\lambda z)|\ge\cos(1)I_0(\re(\lambda z))$ and $|I_1(\lambda z)|\le I_0(\re(\lambda z))$. On any later panel the disk satisfies $\re z\ge a/2$ and $|z|\le5a/2$. The product for $I_0$ with $j_k$ the positive zeros of the ordinary Bessel function $J_0$ gives
\[
 A(w)=\sum_{k\ge1}\frac{2w}{j_k^2+w^2},\qquad
 |A(w)|\le\frac{|w|}{\re w}A(|w|)\quad(\re w>0),
\]
because $|j_k^2+w^2|\ge(\re w/|w|)(j_k^2+|w|^2)$ \cite[\S\S10.21, 10.27]{DLMF}. Thus both integrands are holomorphic and bounded by $1000$ on the required disks. Cauchy's derivative estimate and the Gauss remainder \cite[\S3.5]{DLMF} give a total error at most $1000T/[(2N+1)\binom{2N}{N}^2]$ with $N=30$. The bounds include the error of the quadrature rule separately from arithmetic rounding. The intervals agree with the decimal calculation throughout the grid. At the lower and upper endpoints for $\lambda$ in \eqref{eq:floor-zero}, $2(H_0-c(\lambda))$ belongs to $(2.96,2.98)\cdot10^{-9}$ and $(-1.48,-1.46)\cdot10^{-9}$, respectively. Monotonicity of $m,c$ gives the area and ratio intervals.

\subsection{The limiting ratio}
For \eqref{eq:lobeconstants} compute $t_a,\mathcal H(a)$ by 160-bit ball integration over $[0,L]$, $L=14$, with absolute and relative targets $10^{-30}$. Each finite integral must return an enclosure of radius below $10^{-26}$. The omitted tails are nonnegative and at most $(L+1/L)\ee^{-L^2/2}$ and $(\log2)\ee^{-L^2/2}$, respectively. The binary entropy integrand uses $\log(1+\ee^{-2ax})+2ax/(1+\ee^{2ax})$ with logarithmic branch checks in complex integration. At $a_0=2.544192$ this gives
\[
 1.02716850371957506<\kappa(a_0)<1.02716850371957508 .
\]
For a global lower bound on $[0,4]$, bisect a parameter interval $[l,r]$ at $q=(l+r)/2$. By \eqref{eq:tangent}, for $t\in[t_l,t_r]$,
\[
 \log\kappa(a(t))\ \ge\
 \log L_0+\tfrac12\log[2(2-t^2)]-\mathcal H(q)+q(t-t_q).
\]
This lower function is concave, so it suffices to test both endpoints. Retain an interval if both exponentiated lower bounds exceed $1.027168503719$, and split it otherwise. The check terminates with 42 intervals. Equation~\eqref{eq:kder} covers the remaining half-line. The upper bound needs only $a_0$, with no assumption that its rounded value is an exact optimizer.

For the finite-cost constant, integrating by parts yields
\[
 D_0=\frac4{\pi^2}\int_0^\infty -b\log P(b)\,\dd b
 \in(0.26992784663327,0.26992784663329).
\]
Indeed $P'=2\varphi_{\mathrm N}$ and the boundary terms vanish. The finite integral is enclosed on $[2^{-54},14]$ by the same ball method. Near zero use $P(b)\ge\sqrt{2/\pi}\,b\ee^{-b^2/2}$ and beyond $14$ use $-\log P(b)\le4\varphi_{\mathrm N}(b)/b$. These estimates also give a direct check of finiteness.

\subsection{Numerical trials, figures, and formal scope}
The trial directions in Table~\ref{tab:trial} come from constrained sequential quadratic programming with gradients obtained from conditional covariance matrices. The companion code also solves the first-order equations at the smallest deficits. Independent adaptive radial quadrature uses 2,048 equispaced angles for the final check. The reported cost residuals are below $2\cdot10^{-10}$. These are floating-point diagnostics. A small residual cannot certify global optimality. Figures~\ref{fig:compare} and~\ref{fig:dynamics} contain their plotting data and formulas directly in the source. The supplement  ($\text{V4\_Entropy\_and\_Covariance\_Verification\_Supplement.zip}$) records the numerical environment, the full candidate vectors, outward endpoints, and separate Monte Carlo and symbolic checks. None of the single-mode optimization or spin results is attributed to a proof assistant.

\end{document}